\documentclass[a4paper,11pt]{article}
\usepackage{jheppub}

\usepackage{eurosym}
\usepackage{amssymb}
\usepackage{amsfonts}
\usepackage{amsmath, nccmath, bbm}
\usepackage{graphicx,epsfig,xcolor}
\usepackage{tikz}
\usetikzlibrary{positioning, arrows.meta, calc}
\usepackage{multirow}
\usepackage{booktabs, array, tabularx}
\usepackage{fancyhdr}
\usepackage{float}
\definecolor{ikb}{rgb}{0, 0.184,0.655}
\definecolor{cerise}{rgb}{0.87, 0.19, 0.39}
\definecolor{customgreen}{rgb}{0.255, 0.702, 0.635}
\usepackage[justification=raggedright, font=footnotesize]{caption}
\usepackage[numbers,square,sort&compress]{natbib}
\hypersetup{
    colorlinks=true,
    linkcolor=ikb,
    urlcolor=ikb,
    citecolor=ikb,
    anchorcolor=ikb
}

\newbox\mybox

\newcommand\fverb{\setbox\mybox=\hbox\bgroup\verb}
\newcommand\fverbdo{\egroup\medskip\noindent\fbox{\unhbox\mybox}\ }
\newcommand\fverbit{\egroup\item[\fbox{\unhbox\mybox}]}

\newcommand{\cH}{\ensuremath{\mathcal{H}}}
\newcommand{\cK}{\ensuremath{\mathcal{K}}}
\newcommand{\cG}{\ensuremath{\mathcal{G}}}

\title{Bi-Hamiltonian deformations of the Pais--Uhlenbeck model}

\author[a]{Alexander Felski}
\author[b]{\!, Andreas Fring}

\affiliation[a]{Advanced Institute for Materials Research, Tohoku University, Sendai, Japan}
\affiliation[b]{Department of Mathematics, City St George's, University of London,  Northampton Square, \\ London EC1V 0HB, UK}

\emailAdd{alexander.felski.d8@tohoku.ac.jp}
\emailAdd{a.fring@city.ac.uk}

\abstract{
We investigate bi-Hamiltonian deformations of the degenerate Pais-Uhlenbeck oscillator. 
In its two-dimensional representation at equal frequencies, the free system is superintegrable and admits four compatible constant Poisson structures, whose recursion operators generate Lenard-Magri sequences in hyperbolic, parabolic and elliptic regimes. 
We establish that genuinely nonlinear position-dependent interactions $V(x,y)$ admitting a constant bi-Hamiltonian structure are characterized by a single linear partial differential equation, whose coefficients are determined by the recursion operator. 
The sign of its discriminant relates the algebraic classification of the recursion operators to the structure of the admissible interactions and the resulting dynamics. 
The solutions comprise polynomial interactions of wave, Jordan and harmonic type, as well as general non-polynomial interactions, and include previously studied integrable ghostly systems as special cases. 
We demonstrate the functional independence of the two conserved Hamiltonians in involution, thereby establishing Liouville integrability independently of the explicit form of the interaction. 
On regular branches of a nonlinear coordinate transformation, we construct equivalent single-variable fourth-order equations, non-degenerate higher time-derivative Lagrangians and their associated Ostrogradsky Hamiltonians, together with explicit bi-Hamiltonian formulations. 
For regular quadratic deformations, the three regimes yield Pais-Uhlenbeck equations with distinct real, repeated real and complex conjugate squared frequencies, respectively. 
In particular, the simplest nilpotent deformation recovers both the standard Lagrangian and the secular dynamics of the degenerate Pais-Uhlenbeck oscillator.
}  

 
\begin{document}
\maketitle
 	
\pagestyle{fancy}
\fancyhead{} 
\fancyhead[LE,RO]{\small\itshape Bi-Hamiltonian deformations of the Pais--Uhlenbeck model} 
 	
\renewcommand{\headrulewidth}{0.4pt}


\section{Introduction}

Higher time-derivative theories have long been of interest in theoretical physics, most prominently in quantum field theory and gravity, where the additional derivatives improve the ultraviolet behavior \cite{pais1950field, stelle1977renormalization}. 
Despite such appealing features, their canonical formulation following Ostrogradsky \cite{ostrogradsky1850memoires, woodard2007avoiding} generically yields Hamiltonians that are unbounded from below, so that these theories are plagued by ghost states and potential instabilities \cite{hawking2002living, smilga2017classical}.

Among the simplest and most extensively studied models of this type is the Pais--Uhlenbeck oscillator \cite{pais1950field}, governed by a linear fourth-order equation of motion with two characteristic frequencies. 
In the non-degenerate case, its classical and quantum properties have been studied extensively. 
A variety of inequivalent Hamiltonian formulations has been established \cite{bolonek2005hamiltonian, damaskinsky2006remarks, mostafazadeh2010hamiltonian, andrzejewski2014hamiltonian, elbistan2023various}, and the resulting bi-Hamiltonian structure has been exploited to construct ghost-free representations \cite{felski2026lie, felski2026three} and quantizations \cite{fring2025quantisations, fring2025ghost}. 
At equal frequencies, however, the situation becomes more subtle.
The transformation between the fourth-order equation and its two-oscillator
representation becomes singular in the equal-frequency limit, with the latter failing
to reproduce the secular solutions of the degenerate fourth-order equation \cite{mannheim2005dirac, bolonek2006comment, kaparulin2020resonance}, and its algebraic structure has been analyzed only recently \cite{fring2026spectrum, fring2026hidden}.

The inclusion of interactions poses an additional, more fundamental, challenge.
Generic interactions do not preserve the multi-Hamiltonian structure of the free model \cite{felski2026three} and are usually expected to give rise to runaway solutions.
Stable or integrable interacting ghostly systems thus require specific interactions \cite{smilga2009comments, pavsic2013stable, deffayet2022ghosts, deffayet2023global, diez2024foundations, damour2022dynamical}. 
Nevertheless, integrable interacting Pais--Uhlenbeck models with a bi-Hamiltonian structure have been identified \cite{felski2026conformal, felski2026curl}, including a curl-force system~\cite{berry2012classical, berry2015hamiltonian} with indefinite kinetic term. 
These examples motivate a systematic characterization of interactions compatible with such a structure.

In this study, we provide a systematic characterization of position-dependent interactions admitting a
constant bi-Hamiltonian structure. 
Our starting point is the two-dimensional representation of the Pais--Uhlenbeck oscillator at equal frequencies, which is superintegrable and displays a semisimple resonance, in contrast to the secular dynamics of the degenerate fourth-order equation. 
We establish that the free system admits precisely a four-dimensional space of constant Poisson tensors and
investigate how the associated Hamiltonian formulations can be preserved under the introduction of
interactions.
Our central result is that the admissible position-dependent interactions $V(x,y)$ are characterized by the
linear partial differential equation
\begin{equation}
    (b_1 \partial_x^2 - 2a\, \partial_x \partial_y - b_2 \partial_y^2) \, V(x,y) = 0 \, ,
\end{equation}
whose constant coefficients are determined by the spatial sector of the recursion operator relating the
two Hamiltonian formulations. 
Remarkably, the algebraic classification of these recursion operators is thus inherited by the differential equation governing the interactions. The sign of the discriminant
\begin{equation}
    \Omega = a^2+b_1b_2 
\end{equation}
distinguishes hyperbolic, parabolic and elliptic regimes, giving rise to three families of interactions
parametrized by arbitrary functions of the corresponding characteristic coordinates.
The classification is not restricted to polynomial interactions and includes previously identified integrable curl-force systems as special cases \cite{felski2026curl}. 
For the canonical Hamiltonian formulation, the differential constraint provides a necessary and sufficient condition for the existence of a distinct constant second Poisson structure, with the resulting Hamiltonians providing two functionally independent conserved quantities in involution.

We subsequently establish a connection between these interacting systems and nonlinear single-variable
fourth-order equations. 
Whereas the transformation to higher time-derivative variables becomes singular in the free equal-frequency limit, the introduction of interactions can restore its invertibility. 
We identify the conditions under which this transformation exists and construct the associated higher time-derivative bi-Hamiltonian formulations explicitly. 
In particular, the simplest nilpotent interaction recovers the secular dynamics of the degenerate Pais–Uhlenbeck equation, which is absent in its free two-dimensional representation.

Our manuscript is organized as follows. 
In Sec.~\ref{s2} we recall the bi-Hamiltonian structure of the model in its two-dimensional representation and identify the additional Poisson structures at equal frequencies. 
General recursion operators and the resulting Lenard--Magri chains are discussed in Sec.~\ref{s3}. 
Section~\ref{s4} then classifies the position-dependent interactions preserving a constant bi-Hamiltonian structure, while the corresponding higher time-derivative formulations are constructed and illustrated by explicit examples in Sec.~\ref{s5}. 
We conclude in Sec.~\ref{s7}.


\section{Multi-Hamiltonian structure of the Pais--Uhlenbeck model}
\label{s2}

The Pais--Uhlenbeck model \cite{pais1950field} is a foundational higher time-derivative model, governed by the one-dimensional fourth-order dynamical equation 
\begin{equation}
\label{eq: PU eom}
    q^{(4)}+ \alpha\, \ddot{q} +\beta\, q = 0 \, .
\end{equation}
It admits a well established two-dimensional representation through the difference of two harmonic oscillators~\cite{pais1950field, mannheim2005dirac}
\begin{equation}
\label{eq: H1}
    \cH_1 = \mfrac{1}{2} (p_x ^2-p_y^2) + \mfrac{1}{2} (\omega_1^2 x^2- \omega_2^2 y^2) \, ,
\end{equation}
where $\alpha = \omega_1^2+  \omega_2 ^2$ and $\beta = \omega_1^2\, \omega_2 ^2$.
This gives rise to the dynamical flow in Euclidean phase space
\begin{equation}
\label{eq: flow v}
    \vec{v} = (
    \mfrac{\partial \cH_1}{\partial p_x},
    \mfrac{\partial \cH_1}{\partial p_y},
    -\mfrac{\partial \cH_1}{\partial x},
    -\mfrac{\partial \cH_1}{\partial y}
    )^T 
    =
    ( p_x, - p_y, -\omega_1^2 x, \omega_2^2 y )^T
\end{equation}
and is by construction associated with the canonical Poisson structure having the tensor
\begin{equation}
    J_1 = \scalebox{0.8}{$\begin{pmatrix}
        0 & 0 & 1 & 0 \\
        0 & 0 & 0 & 1 \\
        -1 & 0 & 0 & 0 \\
        0 & -1 & 0 & 0
    \end{pmatrix}$} \, .
\end{equation}
Since the two oscillator subspaces remain completely separated, the energy of each oscillator provides a conserved quantity in itself. 
Following Liouville--Arnold's theorem for this system with four-dimensional phase space, these two constants thus identify the model as Liouville integrable. 

Instead of the two subspace energies, the two conserved quantities are commonly given as their difference $\cH_1$ and their sum 
\begin{equation}
    \cH_2 = \mfrac{1}{2} (p_x ^2+p_y^2) + \mfrac{1}{2} (\omega_1^2 x^2+ \omega_2^2 y^2) \, .
\end{equation}
Notably, this second quantity gives rise to the same dynamical flow under the Poisson structure with tensor 
\begin{equation}
    J_2 = \scalebox{0.8}{$\begin{pmatrix}
        0 & 0 & 1 & 0 \\
        0 & 0 & 0 & -1 \\
        -1 & 0 & 0 & 0 \\
        0 & 1 & 0 & 0
    \end{pmatrix}$} \, ,
\end{equation}
identifying a second distinct Hamiltonian formulation~\cite{bolonek2005hamiltonian, damaskinsky2006remarks, felski2026lie} and identifying the Pais--Uhlenbeck model as a \emph{bi-Hamiltonian} system in the sense of Magri \cite{magri1978simple}. 

In a standard differential geometric formulation of this setting~\cite{blaszak1998multi}, the equations of motion 
(\ref{eq: flow v}) are cast into the general form 
\begin{equation}
\label{eq: flow V}
    \mfrac{\mathrm{d}\vec{z}}{\mathrm{d}t}  = \vec{V}(\vec{z})
    \, ,
\end{equation}
in terms of a phase-space vector $\vec{z} = (x,y,p_x,p_y)^T$ and a differential operator $V = \sum_i v_i \,\partial_{z_i}$, which acts as a vector field when interpreted as a derivation on $C^\infty(\mathbb{R}^4)$. 
This vector field is generated by the Hamiltonian $\cH_i$ under the Poisson bracket $\{\cdot, \cdot\}_i$ with the Poisson tensor $J_i$:
\begin{equation}
\label{eq: biHam flow}
    \vec{v} = \{\vec{z}, \cH_i\}_i = J_i \, \nabla \cH_i \, , \quad i \in \{1,2\} 
    \quad \text{and thus} \quad 
    J_1 \, \nabla \cH_1 = J_2 \, \nabla \cH_2 
    \, .
\end{equation}
Both Poisson structures are compatible, that is any linear combination $J_1-\lambda J_2$ of the Poisson tensors with constant real coefficient $\lambda$ is itself a valid Poisson tensor (antisymmetric and satisfying the Jacobi identity).
Further, both Hamiltonians are conserved along the dynamical flow, 
\begin{equation}
    \mfrac{\mathrm{d}\cH_i}{\mathrm{d}t} = (\nabla \cH_i)^T \, J_i \, \nabla \cH_i = 0 
    \, , \quad i \in\{1,2\}\, ,
\end{equation}
and they are in mutual involution
\begin{align}
\begin{split}
    &\{\cH_1,\cH_2\}_1 = (\nabla \cH_1)^T \, J_1 \, \nabla \cH_2 = (\nabla \cH_2)^T \, J_2 \, \nabla \cH_2 = 0 
    \, , \\
    &\{\cH_1,\cH_2\}_2 = (\nabla \cH_1)^T \, J_2 \, \nabla \cH_2 = (\nabla \cH_1)^T \, J_1 \, \nabla \cH_1 = 0
    \, .
\end{split}\label{eq: involution}
\end{align}
The relation (\ref{eq: biHam flow}) of the bi-Hamiltonian system is readily recast as
\begin{equation}
  \nabla \cH_2 = R \, \nabla \cH_1  \qquad \text{with} \qquad R = (J_2)^{-1} J_1 \, ,
\end{equation}
so that the gradient $\nabla \cH_2$ is generated from $\nabla \cH_1$ through the application of the recursion operator $R$.
This connection is naturally iterated into a chain of conserved quantities in involution following the Lenard--Magri recursion scheme~\cite{gardner1974korteweg, magri1978simple, olver1977evolution} $\nabla \cK_{i+1} = R \, \nabla \cK_i$, $i \in \mathbb{Z}$, with $\cK_0 \equiv \cH_1$ and $\cK_1 \equiv \cH_2$; that is $\nabla \cK_i = R^i \nabla\, \cK_0$:
\begin{equation}
\label{eq: nondeg hierarchy}
    \cdots\,\,
    \begin{matrix} 
        \xrightarrow{\hspace{0.4cm}R\hspace{0.4cm}} \\[-0.7em] 
        \xleftarrow[\hspace{0.25cm}R^{-1}\hspace{0.25cm}]{} 
    \end{matrix}
    \,\, \nabla \cK_{-1} \,\,
    \begin{matrix} 
        \xrightarrow{\hspace{0.4cm}R\hspace{0.4cm}} \\[-0.7em] 
        \xleftarrow[\hspace{0.25cm}R^{-1}\hspace{0.25cm}]{} 
    \end{matrix}
    \,\, \nabla \cK_0 \,\,
    \begin{matrix} 
        \xrightarrow{\hspace{0.4cm}R\hspace{0.4cm}} \\[-0.7em] 
        \xleftarrow[\hspace{0.25cm}R^{-1}\hspace{0.25cm}]{} 
    \end{matrix}
    \,\, \nabla \cK_1 \,\,
    \begin{matrix} 
        \xrightarrow{\hspace{0.4cm}R\hspace{0.4cm}} \\[-0.7em] 
        \xleftarrow[\hspace{0.25cm}R^{-1}\hspace{0.25cm}]{} 
    \end{matrix}
    \,\, \cdots
\end{equation}

In infinite-dimensional integrable systems, these iterated gradients may give rise to additional functionally independent conserved quantities, which link into an infinite chain \cite{magri1978simple}.
In finite dimensional systems, such as the two-dimensional representation of the Pais--Uhlenbeck oscillator,
this is however not the case, since the number of distinct conserved quantities in involution is limited to a finite number.
As such, Lenard--Magri chains in such systems necessarily begin to generate functionally dependent conserved quantities $\cK_i$; the chains then either close into cycles, or form non-periodic sequences, including non-diagonalizable sequences of Jordan type~\cite{fernandes1994completely, brouzet1990systemes}.
Notably, for the bi-Hamiltonian formulation with $\cH_1$, $\cH_2$ and $J_1$, $J_2$ above, the recursion operator $R$ links them into the simple cyclic recursion 
\begin{equation}
\label{eq: gen PU recursion}
    \nabla \cH_1 \,\,
    \begin{matrix} 
        \xrightarrow{\hspace{0.4cm}R\hspace{0.4cm}} \\[-0.7em] 
        \xleftarrow[\hspace{0.25cm}R\hspace{0.4cm}]{} 
    \end{matrix}
    \,\, \nabla \cH_2 \, , \qquad R^2 = \mathbbm{1}\,.
\end{equation}
This cycle is minimal in the sense that it exhausts all Hamiltonian formulations of the flow with constant Poisson tensor:
A general constant, invertible, antisymmetric $J$ admitting a Hamiltonian $\cG$ with $J \nabla \cG = \vec{v}$ implies that $J^{-1}\vec{v}$ is a gradient, that is its Jacobian is symmetric or equivalently
\begin{equation}
\label{eq: J compat}
    A\, J + J A^T = 0 \, , \qquad 
    A = \mfrac{\partial \vec{v}}{\partial \vec{z}} \, .
\end{equation}
Thus $A^2 J = -A J A^T = J (A^T)^2$ also, and noting that  $A^2 = -D = -\text{diag}(\omega_1^2, \omega_2^2, \omega_1^2, \omega_2^2)$, a general constant Poisson tensor $J$ must then commute with $D$, i.e. $(D_{ii} - D_{jj})\, J_{ij} = 0$. For $\omega_1 \neq \omega_2$ this leaves precisely
\begin{equation}
    J = \mu_1 J_1 + \mu_2 J_2 \, , \qquad \mu_1, \mu_2 \in \mathbb{R} \, .
\end{equation}
Thus (\ref{eq: gen PU recursion}) reduces a generic recursion sequence with combinations of the two independent gradients to only these two constituents, whose Hamiltonians $\cH_1$, $\cH_2$ span a Cartan subalgebra of the Lie algebra $\mathfrak{sp}(4,\mathbb{R})$ of quadratic observables under either of the Poisson brackets $\{\cdot,\cdot\}_1$ and $\{\cdot,\cdot\}_2$, and establishes a cyclic closure of the Lenard--Magri chain.

All possible gradients within the vector space $V = \text{span}(\nabla \cH_1, \nabla \cH_2)$ which generate the same motion $\vec{v}$, can be constructed from the bi-Hamiltonian pair through a generating function approach, cf.\ \cite{bolonek2005hamiltonian}: 
Since $J_1$ and $J_2$ form compatible Poisson structures, any combination $J_g = \mu_1 J_1 + \mu_2 J_2$ with $\mu_{1}, \mu_2 \in \mathbb{R}$, is itself a Poisson tensor. A new Hamiltonian $\cG(\mu_1,\mu_2)$ which generates the dynamical flow with respect to this Poisson structure must then satisfy
\begin{equation}
    (\mu_1 J_1 + \mu_2 J_2) \, \nabla \cG(\mu_1, \mu_2) = \vec{v}\, .
\end{equation} 
This condition is readily rewritten as 
\begin{equation}
    (\mu_1 R +\mu_2) \, \nabla \cG(\mu_1, \mu_2) = (J_2)^{-1} \vec{v} = \nabla \cH_2 
    \,\,\, \to \,\,\,
    \nabla G(\mu_1, \mu_2) = [(\mu_1 R +\mu_2)^{-1} R] \, \nabla \cH_1\, ,
\end{equation}
giving rise to 
\begin{equation}
    \cG(\mu_1, \mu_2) 
    = \mfrac{\mu_1\cH_1 - \mu_2 \cH_2}{\mu_1^2-\mu_2^2} \, , \qquad J_g \nabla \cG(\mu_1, \mu_2) = \vec{v}\, , \qquad \mu_1^2 \neq \mu_2^2\, .
\end{equation}
This generating function covers every Hamiltonian formulation of $\vec{v}$ with constant Poisson tensor for non-degenerate frequencies $\omega_1$ and $\omega_2$.
\\


\subsection{Degenerate Pais--Uhlenbeck model}
\label{ssec: degenerate}

For the two-dimensional representation of the Pais--Uhlenbeck oscillator, the identification of $\{\cH_1, \cH_2\}$ as a Cartan subalgebra for the dynamical symmetry algebra of the model is ensured to describe a maximal set of quantities in involution due to the integrability limit.
However, this does not exclude further Hamiltonian formulations of the dynamical flow with linearly independent gradients, which indeed appear at degenerate frequencies.

In the case of the degenerate oscillator frequencies $\omega_1 = \omega_2 = \omega$, the two-dimensional representation displays a semisimple resonance~\cite{kaparulin2020resonance, fring2026spectrum}: the linear flow $\vec{v}$ remains diagonalizable and all solutions stay bounded. 
This equal-frequency system is (maximally) superintegrable
and possesses a third independent conserved quantity 
\begin{equation}
    \cH_3 = -p_x p_y + \omega^2 x y \, ,
\end{equation}
which, with the Poisson tensor 
\begin{equation}
    J_3 = \,\scalebox{0.8}{$\begin{pmatrix}
        0 & 0 & 0 & -1 \\
        0 & 0 & 1 & 0 \\
        0 & -1 & 0 & 0 \\
        1 & 0 & 0 & 0
    \end{pmatrix}$} \, ,
\end{equation}
generates the same flow.
The three quantities are functionally independent, since all $3\times3$ minors of $\partial(\cH_1,\cH_2,\cH_3)/\partial(x,y,p_x,p_y)$ are proportional to $(p_x y + p_y x) \neq 0$. 
Certainly, not all three conserved quantities $\cH_1$, $\cH_2$ and $\cH_3$ can be in involution simultaneously, but each pair of them defines a valid bi-Hamiltonian formulation. 
The system then satisfies
\begin{align}
    &\vec{v} =  J_1 \, \nabla \cH_1 = J_2 \, \nabla \cH_2 \, , \quad \text{with} \quad R = R_{12} = (J_2)^{-1} J_1\, , \label{eq: R12 def} \\
    &\vec{v} =  J_2 \, \nabla \cH_2 = J_3 \, \nabla \cH_3 \, , \quad \text{with} \quad R_{23} = (J_3)^{-1} J_2\, , \\
    &\vec{v} =  J_1 \, \nabla \cH_1 = J_3 \, \nabla \cH_3 \, , \quad \text{with} \quad R_{13} = (J_3)^{-1} J_1\, , \label{eq: R13 def}
\end{align}
and their recursion sequences are found to generate the cyclic relations
\begin{equation}
\label{eq: deg PU recursion}
    \nabla \cH_1 \,\,
    \begin{matrix} 
        \xrightarrow{\hspace{0.3cm}R_{12}\hspace{0.3cm}} \\[-0.7em] 
        \xleftarrow[\hspace{0.3cm}R_{12}\hspace{0.3cm}]{} 
    \end{matrix}
    \,\, \nabla \cH_2 \,,  
    \qquad
    \nabla \cH_2 \,\,
    \begin{matrix} 
        \xrightarrow{\hspace{0.3cm}R_{23}\hspace{0.3cm}} \\[-0.7em] 
        \xleftarrow[\hspace{0.3cm}R_{23}\hspace{0.3cm}]{} 
    \end{matrix}
    \,\, \nabla \cH_3 \,
\end{equation}
and 
\begin{equation}
\label{eq: deg PU recursion 2}
    \nabla \cH_1 \,\,
        \xrightarrow{\hspace{0.3cm}R_{13}\hspace{0.3cm}}  
    \,\, \nabla \cH_3 \,\,
        \xrightarrow{\hspace{0.3cm}R_{13}\hspace{0.3cm}} 
    \,\, -\nabla \cH_1 \,\,
       \xrightarrow{\hspace{0.3cm}R_{13}\hspace{0.3cm}} 
    \,\, -\nabla \cH_3 \,\,
       \xrightarrow{\hspace{0.3cm}R_{13}\hspace{0.3cm}} 
    \,\, \nabla \cH_1 \, .
\end{equation}
Notably, while both $R_{12}$ and $R_{23}$ are involutions, $R_{12}^2 = R_{23}^2 = \mathbbm{1}$, the third recursion operator $R_{13}$ twists the recursion after two iterations ($R_{13}^2 = -\mathbbm{1}$) and closes the cycle only after four steps. 
Together, the cyclic recursion sequences form an interlinked net of independent gradients in pairwise involution: 
\begin{equation}
\label{degenerate hierarchy}
\tikz[baseline=-0.5ex, scale=0.9, every node/.style={transform shape}]{
  \node (H2) at (90:1.7) {$\nabla\cH_2$};
  \node (H1) at (210:1.7) {$\nabla\cH_1$};
  \node (H3) at (330:1.7) {$\nabla\cH_3$};
  \node at (150:1) {\rotatebox{60}{\footnotesize $R_{12}^2 = \mathbbm{1}$}};
  \node at (270:1) {\rotatebox{0}{\footnotesize $R_{13}^2 = -\mathbbm{1}$}};
  \node at (30:1)  {\rotatebox{-60}{\footnotesize $R_{23}^2 = \mathbbm{1}$}};
  \path[->, >=stealth, semithick]
    (H1) edge[bend left=35] (H2) 
    (H2) edge[bend left=15] (H1)
    (H2) edge[bend left=35] (H3) 
    (H3) edge[bend left=15] (H2)
    (H3) edge[bend left=35] (H1) 
    (H1) edge[bend left=15] (H3);
}
\end{equation}

In order to understand the algebraic structure of this interlinked network, one can now examine the interplay of the distinct sequences at the shared gradients by examining the commutation relation of their respective recursion operators. 
Specifically, one finds that they anticommute
\begin{align}
\label{eq: rec anticomm}
    R_{12}R_{13} + R_{13}R_{12} = 0 \, ,\qquad
    R_{23}R_{13} + R_{13}R_{23} = 0 \, ,\qquad
    R_{12}R_{23} + R_{23}R_{12} = 0 \, ,
\end{align}
establishing Clifford algebras $Cl_{1,1}(\mathbb{R})$ at both $\nabla\cH_1$ and $\nabla \cH_3$, and  $Cl_{2,0}(\mathbb{R})$ at $\nabla\cH_2$.
In fact, they satisfy the commutator relations
\begin{equation}
\label{eq: rec comm}
    [R_{12}, R_{23}] = -2R_{13}\, , \qquad
    [R_{23}, R_{13}] = 2R_{12}\, , \qquad
    [R_{13}, R_{12}] = 2R_{23}\, .
\end{equation}
These commutator relations identify the Lie algebra generated by the three recursion operators as $\mathfrak{so}(2,1)$.
In addition to this continuous algebraic structure, the recursion operators generate a discrete group that admits a natural interpretation in terms of the Weyl group of $B_2$.
To establish this correspondence, we restrict the recursion operators to their spatial sector, where
\begin{equation}
    R_{12}^{(xy)} = \begin{pmatrix}
        1 & 0 \\
        0 & -1
    \end{pmatrix} \, , \qquad
    R_{23}^{(xy)} = \begin{pmatrix}
        0 & 1 \\
        1 & 0
    \end{pmatrix} \, .
\end{equation}
These matrices are precisely the Weyl reflections associated with the simple roots $\alpha_2=e_2$ and $\alpha_1=e_1-e_2$, respectively, of the root system
\begin{equation}
    \Delta_{B_2} = \{\pm e_1, \pm e_2, \pm e_1 \pm e_2\} \, ,
\end{equation}
where $e_1$ and $e_2$ constitute an orthonormal basis.
The two reflections thus generate the Weyl group $\mathcal{W}(B_2)\cong D_4$, the dihedral group of order eight.
Moreover, from the definitions (\ref{eq: R12 def})--(\ref{eq: R13 def}) and the anticommutation relations (\ref{eq: rec anticomm}), we have
\begin{equation}
    R_{13} = R_{23}R_{12} \, , \qquad
    -R_{13} = R_{12}R_{23} \, .
\end{equation}
Their spatial restrictions therefore constitute the two inverse Coxeter elements of $\mathcal{W}(B_2)$~\cite{humphreys1990reflection}, with Coxeter number $h=4$.
The analogous action on the momentum sector extends this Weyl group representation to the full four-dimensional space.
The length-four recursion cycle (\ref{eq: deg PU recursion 2}) thus reflects the order of the Coxeter element. 

When lifting the structure from the gradients to the associated conserved quantities $\cH_1$, $\cH_2$ and $\cH_3$ using the recursion operator relations, one finds that 
\begin{equation}
\label{eq: Poisson cross}
    \{\cH_1, \cH_2\}_3 = \vec{v}^T R_{23} \nabla\cH_1 \, , \quad 
    \{\cH_1, \cH_3\}_2 = \vec{v}^T R_{23} \nabla\cH_1 \, , \quad 
    \{\cH_2, \cH_3\}_1 = \vec{v}^T R_{23} \nabla\cH_1 \, , \quad 
\end{equation}
where, using the specific form of the Poisson tensors and $\nabla \cH_1$,  
\begin{equation}
    \vec{v}^T R_{23} \nabla\cH_1 = -2\omega^2( x p_y+ y p_x ) \equiv \omega^2 L\, .
\end{equation}
This hyperbolic angular momentum operator (squeezing generator) can be expressed in terms of the functionally independent quantities as: 
\begin{equation}
\label{eq: HL}
    \tfrac{1}{4} \omega^2 L^2 = \cH_2^2 -\cH_1^2 -\cH_3^2\, .
\end{equation}
Despite this functional dependence, $L$ itself generates the dynamical flow $\vec{v}$ with
\begin{equation}
\label{eq: H4 J4}
    \cH_4 = -\tfrac{\omega}{2} L = \omega\, (x p_y + y p_x) \, , \qquad \text{and} \quad
    J_4 = \scalebox{0.8}{$\begin{pmatrix}
        0 & \omega^{-1} & 0 & 0 \\
        -\omega^{-1} & 0 & 0 & 0 \\
        0 & 0 & 0 & -\omega \\
        0 & 0 & \omega & 0
    \end{pmatrix}$} \, ,
\end{equation}
and does not lie in $\text{span}(J_1, J_2, J_3)$.
Although the four Hamiltonians are functionally dependent through the Casimir relation (\ref{eq: HL}), they are linearly independent as quadratic functions on phase space. 
Together, however, these four Poisson structures exhaust all Hamiltonian formulations with constant Poisson tensor, as again follows from the condition (\ref{eq: J compat}), whose solution space is four-dimensional for the degenerate-frequency flow.

The additional recursion operators $R_{i4} = (J_4)^{-1} J_i$, $i \in \{1,2,3\}$, mapping $\nabla \cH_i \to \nabla \cH_4$, satisfy $R_{14}^2 = R_{34}^2 = -\mathbbm{1}$ and $R_{24}^2 = \mathbbm{1}$, and factorize as
\begin{equation}
\label{eq: R a4}
    R_{14} = -R_{23}\, \Gamma \, , \qquad
    R_{24} = -R_{13}\, \Gamma \, , \qquad
    R_{34} = R_{12}\, \Gamma \, , 
\end{equation}
with 
\begin{equation}
\label{eq: Omega}
    \Gamma = \tfrac{1}{\omega} A^T = \scalebox{0.8}{$\begin{pmatrix}
        0 & 0 & -\omega & 0 \\
        0 & 0 & 0 & \omega \\
        \omega^{-1} & 0 & 0 & 0 \\
        0 & -\omega^{-1} & 0 & 0
    \end{pmatrix}$} = R_{12} R_{13} R_{14} \, ,
\end{equation}
where $A = \partial \vec{v}/\partial \vec{z}$ is the Jacobian of the degenerate flow, cf. (\ref{eq: J compat}). Here, at degenerate frequencies, $A^2 = -\omega^2 \mathbbm{1}$, so that $\Gamma^2 = -\mathbbm{1}$, and by (\ref{eq: J compat}) every recursion operator $R_{ij} = (J_j)^{-1} J_i$ commutes with $\Gamma$.
The network (\ref{degenerate hierarchy}) acquires a fourth node $\nabla \cH_4$, linked to the other three through cycles of length two or four:
\begin{equation}
\label{degenerate hierarchy 4}
\tikz[baseline=-0.5ex, scale=0.9, every node/.style={transform shape},
      mid/.style={coordinate, pos=0.5}]{
  \def\r{3.0}
  \node (H2) at (90:\r) {$\nabla\cH_2$};
  \node (H1) at (210:\r) {$\nabla\cH_1$};
  \node (H3) at (330:\r) {$\nabla\cH_3$};
  \node (H4) at (0,0) {$\nabla\cH_4$};
  \path[->, >=stealth, semithick]
    (H1) edge[bend left=40]  node[mid] (o12) {} (H2)
    (H2) edge[bend right=12] node[mid] (i12) {} (H1)
    (H2) edge[bend left=40]  node[mid] (o23) {} (H3)
    (H3) edge[bend right=12] node[mid] (i23) {} (H2)
    (H3) edge[bend left=40]  node[mid] (o31) {} (H1)
    (H1) edge[bend right=12] node[mid] (i31) {} (H3);
  \path[->, >=stealth, semithick]
    (H1) edge[bend left=24] node[mid] (a14) {} (H4)
    (H4) edge[bend left=24] node[mid] (b14) {} (H1)
    (H2) edge[bend left=24] node[mid] (a24) {} (H4)
    (H4) edge[bend left=24] node[mid] (b24) {} (H2)
    (H3) edge[bend left=24] node[mid] (a34) {} (H4)
    (H4) edge[bend left=24] node[mid] (b34) {} (H3);
  \node at ($(o12)!0.5!(i12)$) {\rotatebox{60}{\footnotesize $R_{12}^2 = \mathbbm{1}$}};
  \node at ($(o23)!0.5!(i23)$) {\rotatebox{-60}{\footnotesize $R_{23}^2 = \mathbbm{1}$}};
  \node at ($(o31)!0.5!(i31)$) {\footnotesize $R_{13}^2 = -\mathbbm{1}$};
  \node at ($(a24)!0.5!(b24)$) {\rotatebox{90}{\scriptsize $R_{24}^2 = \mathbbm{1}$}};
  \node at ($(a14)!0.5!(b14)$) {\rotatebox{30}{\scriptsize $R_{14}^2 = -\mathbbm{1}$}};
  \node at ($(a34)!0.5!(b34)$) {\rotatebox{-30}{\scriptsize $R_{34}^2 = -\mathbbm{1}$}};
}
\end{equation}

At each gradient now three recursion sequences meet. 
Since $\Gamma$ commutes with all recursion operators, the three operators at each node again anticommute mutually, so that the Clifford algebras of (\ref{eq: rec anticomm}) each acquire a third generator: $Cl_{1,2}(\mathbb{R})$ at $\nabla\cH_1$, $\nabla\cH_3$ and $\nabla\cH_4$, and $Cl_{3,0}(\mathbb{R})$ at $\nabla\cH_2$. 
The product of the three operators at a node, such as $R_{12}R_{13}R_{14}$ in (\ref{eq: Omega}), is central and squares to $-\mathbbm{1}$, so that the (transposed) generator of the flow itself plays the role of an imaginary unit. Correspondingly, the commutators of the six recursion operators close into $\mathfrak{so}(2,1) \oplus \Gamma\, \mathfrak{so}(2,1)$, the complexification of the Lie algebra (\ref{eq: rec comm}).
\\

Within one Poisson structure the conserved quantities close linearly: Under $\{\cdot,\cdot\}_1$, the Hamiltonian $\cH_1$ is in involution with $\cH_2$, $\cH_3$ and $\cH_4$, while
\begin{equation}
\label{eq: so21 brackets}
    \{\cH_2, \cH_3\}_1 = -2\omega \cH_4 \, , \qquad \{\cH_2, \cH_4\}_1 = 2\omega \cH_3 \, , \qquad \{\cH_3, \cH_4\}_1 = 2\omega \cH_2 \, .
\end{equation}
Upon rescaling $K_0 = \cH_2/2\omega$, $K_1 = \cH_3/2\omega$ and $K_2 = -\cH_4/2\omega$, these are the $\mathfrak{so}(2,1)$ relations. The quantities $\cH_1$, $\cH_2$, $\cH_3$ and $\cH_4$ thus span the dynamical symmetry algebra $\mathfrak{so}(2,1) \oplus \mathfrak{u}(1) \cong \mathfrak{u}(1,1)$ of the superintegrable flow $ \vec{v}$, with central generator $\cH_1$ and  
(\ref{eq: HL}) as its quadratic Casimir relation, cf.\ \cite{fring2026spectrum, fring2026hidden}. 
\\

Finally, similar to the discussion of the non-degenerate oscillator case, all possible gradients within the vector space $V = \text{span}(\nabla \cH_1, \dots, \nabla \cH_4)$ that generate the same motion $\vec{v}$ can be found from a generating function $G(\nu_1, \dots, \nu_4)$, which is connected from the general Poisson tensor $J_g = \sum_{i=1}^4 \nu_i J_i$ with $\nu_i \in \mathbb{R}$ as 
\begin{equation}
    (\nu_1 J_1 + \nu_2 J_2 +\nu_3 J_3 + \nu_4 J_4)\, \nabla G(\nu_1, \dots, \nu_4) = \vec{v} 
    \, .
\end{equation} 
This is again readily rewritten as 
\begin{align}
\begin{split}
    &(\nu_1 R_{13} +\nu_2 R_{23} +\nu_3 -\nu_4 R_{34}) \, \nabla G(\nu_1, \dots, \nu_4) = (J_3)^{-1} \vec{v} = \nabla \cH_3 \\
    \to \,\,\,&
    \nabla G(\nu_1, \dots, \nu_4) = [(\nu_1 R_{13} +\nu_2 R_{23} +\nu_3 -\nu_4 R_{34})^{-1} R_{13}] \, \nabla \cH_1\, .
\end{split}
\end{align}
Using that the recursion operators $R_{13}$, $R_{23}$, and $R_{34}$, which meet at $\nabla \cH_3$, generate the Clifford algebra $Cl_{1,2}(\mathbb{R})$,
\begin{equation}
    R_{13}^2 = R_{34}^2 = -\mathbbm{1}\, , \qquad R_{23}^2 = \mathbbm{1} \, , 
\end{equation}
and mutually anticommute,
the inverse operator $(\nu_1 R_{13} +\nu_2 R_{23} +\nu_3 -\nu_4 R_{34})^{-1}$ is found directly from the relation
\begin{equation}
    (\nu_1 R_{13} +\nu_2 R_{23} -\nu_4 R_{34} +\nu_3)\, (-\nu_1 R_{13} -\nu_2 R_{23} +\nu_4 R_{34} +\nu_3) = 
    \nu_1^2-\nu_2^2 +\nu_3^2 +\nu_4^2 \, , 
\end{equation} 
so that
\begin{equation}
\label{eq: G4}
    \cG(\nu_1, \dots, \nu_4) 
    = \mfrac{\nu_1\cH_1 - \nu_2 \cH_2 + \nu_3 \cH_3 + \nu_4 \cH_4}{\nu_1^2-\nu_2^2+\nu_3^2+\nu_4^2} \, , \qquad \nu_1^2-\nu_2^2+\nu_3^2+\nu_4^2 \neq 0\, .
\end{equation}
Since $\det J_g = (\nu_1^2-\nu_2^2+\nu_3^2+\nu_4^2)^2$, the condition is the invertibility of $J_g$, and the generating function thus covers every Hamiltonian formulation of $\vec{v}$ with constant Poisson tensor at degenerate frequencies.


\section{General recursion operators}
\label{s3}

Analogously to the initial Lenard--Magri chains we considered, the generic Hamiltonian formulation of the dynamical flow $\vec{v}$ under a Poisson tensor $J_g$ can also be considered to be constructed recursively from a primary gradient $\nabla \cH_\text{init}$,  
\begin{equation}
    \nabla \cG(\nu_1, \dots, \nu_4) = R_g \,\nabla \cH_\text{init}\, , \qquad R_g= (J_g)^{-1}J_\text{init}\, ,
    \qquad J_\text{init}\,\nabla \cH_\text{init} = \vec{v}\, ,
\end{equation} 
through the application of the general recursion operator $R_g$ in the operator algebra 
$R_g \in \text{span}\{\mathbbm{1}, R_{12}, R_{23}, R_{12}R_{23}=-R_{13}\} \,\otimes\, \text{span}\{\mathbbm{1}, \Gamma\}$, the generators of which give rise to the Lie point symmetries of the dynamical flow~\cite{felski2026lie, fring2026hidden}, $X = (R_{ij}^T \vec{z}) \cdot \partial_{\vec{z}}$ : since $R_{ij}$ commutes with $A^T$ by (\ref{eq: J compat}), its transpose $R_{ij}^T = J_i (J_j)^{-1}$ commutes with $A$ and thus maps the Euler vector field $\vec{z}\cdot\partial_{\vec{z}}$, which generates the scaling symmetry of the linear flow $\vec{v}$, to a further symmetry. 
For the eight generators of the operator algebra this yields
\begin{alignat}{2}
    X_1 =&\,\, (\mathbbm{1}\, \vec{z}) \cdot \partial_{\Vec{z}} &&= 
    x \, \partial_x +y \, \partial_y +p_x \partial_{p_x} + p_y \partial_{p_y}\, ,\\
    X_2 =&\,\, (R_{12}\, \vec{z}) \cdot \partial_{\Vec{z}} &&= 
    x \, \partial_x -y \, \partial_y +p_x \partial_{p_x} - p_y \partial_{p_y}\, ,\\
    X_3 =&\,\, (R_{23}\, \vec{z})\cdot \partial_{\Vec{z}} &&= 
    y \, \partial_x +x \, \partial_y -p_y \partial_{p_x} - p_x \partial_{p_y}\, ,\\
    X_4 =& \,\,(-R_{13}\, \vec{z})\cdot \partial_{\Vec{z}} \,\,&&= 
    y \, \partial_x -x \, \partial_y -p_y \partial_{p_x} + p_x \partial_{p_y}\, ,\\
    X_5 =&\,\, (\Gamma^T \vec{z}) \cdot \partial_{\Vec{z}} &&= 
    \omega^{-1} (p_x \partial_x - p_y \partial_y) - \omega\, (x\, \partial_{p_x} - y\, \partial_{p_y})\, ,\\
     X_6 =&\,\, (R_{34}^T \vec{z}) \cdot \partial_{\Vec{z}} &&= 
    \omega^{-1} (p_x \partial_x + p_y \partial_y) - \omega\, (x\, \partial_{p_x} + y\, \partial_{p_y})\, ,\\
    X_7 =&\,\, (-R_{14}^T \vec{z}) \cdot \partial_{\Vec{z}} &&= 
    \omega^{-1} (-p_y \partial_x + p_x \partial_y) - \omega\, (y\, \partial_{p_x} - x\, \partial_{p_y})\, ,\\
    X_8 =&\,\, (-R_{24}^T \vec{z}) \cdot \partial_{\Vec{z}} \,\,&&= 
    -\omega^{-1} (p_y \partial_x + p_x \partial_y) - \omega\, (y\, \partial_{p_x} + x\, \partial_{p_y})\, ,
\end{alignat}
which commute with the flow (\ref{eq: flow V}), $[X_i, V] = 0$, and exhaust its linear symmetries.
With the exception of the scaling $X_1$, these symmetries are Hamiltonian flows of the conserved quantities: $\omega X_5 = V$ is the dynamical flow itself, $\omega X_6$, $\omega X_7$ and $\omega X_8$ are the cross flows $J_1 \nabla\cH_2$, $J_2 \nabla\cH_3$ and $J_1 \nabla\cH_3$, and $\omega X_2$, $\omega X_3$ and $\omega X_4$ are the flows $-J_3 \nabla\cH_4$, $J_1 \nabla\cH_4$ and $J_2 \nabla\cH_4$ generated by the fourth Hamiltonian.

The recursion sequences based on the general recursion operator $R_g$ in the operator algebra can now be characterized as follows.\medskip

Generally, the recursion operator $R_g$ can be decomposed into a central scalar part in $\mathfrak{u}(1)$ and a traceless contribution $\tilde{R}_g$ in $\mathfrak{so}(2,1)\,\oplus\, \Gamma\, \mathfrak{so}(2,1)$, a real combination of the six recursion operators:
\begin{equation}
\label{eq: R decomp}
    R_g = c_1 \mathbbm{1} + \tilde{R}_g\, .
\end{equation}
Importantly $\mathfrak{so}(2,1)\,\oplus\, \Gamma\, \mathfrak{so}(2,1)$ possesses a natural metric, the trace form, whose matrix representation $B_{ij} = \tfrac{1}{4}\text{Tr}(E_i \, E_j)$, $E \in \{R_{12}, R_{23}, R_{24}, R_{13}, R_{14}, R_{34}\}$, evaluates to the specific signature
\begin{equation}
\label{eq: B}
    B = \text{diag}(+1,+1,+1,-1,-1,-1)\, .
\end{equation}
The six recursion operators square to $E_i^2 = B_{ii} \mathbbm{1}$, operators sharing a gradient anticommute, cf.\ (\ref{eq: rec anticomm}), and the three remaining pairwise products equal $\pm\Gamma$, cf.\ (\ref{eq: R a4}). One thus finds
\begin{equation}
\label{eq: Rtilde square general}
    \tilde{R}_g^2 = \tfrac{1}{4} \text{Tr}(\tilde{R}_g^2)\,  \mathbbm{1} - \tfrac{1}{4} \text{Tr}(\Gamma\, \tilde{R}_g^2)\, \Gamma \, .
\end{equation}
The second contribution vanishes, since $J_g \Gamma$ is symmetric by (\ref{eq: J compat}), whereas $J_g \tilde{R}_g = J_\text{init} - c_1 J_g$, and with it $J_g \tilde{R}_g^2$, is antisymmetric.
The square of $\tilde{R}_g$ thus becomes
\begin{eqnarray}
\label{eq: Rtilde square}
    \tilde{R}_g^2 =  \tfrac{1}{4} \text{Tr}(\tilde{R}_g^2)\,  \mathbbm{1} =  c_2 \mathbbm{1}\, ,
\end{eqnarray}
with real $c_2$, so that $\tilde{R}_g$ is semisimple for $c_2 \neq 0$ and nilpotent for $c_2 = 0$; in particular $R_g$ itself is nilpotent for $c_1 = c_2 = 0$.

The general recursion operator $R_g$ thus obeys the quadratic relation
\begin{equation}
\label{eq: Rg quadratic}
    R_g^2 - 2 c_1\, R_g + \rho^2\, \mathbbm{1} = 0 \, , 
    \qquad \text{where} \quad
    \rho^2 = c_1^2 - c_2 \, .
\end{equation}
Multiplying by $R_g^{k-2}$ yields the three-term recurrence
\begin{equation}
\label{eq: Rg recurrence}
    R_g^k = 2c_1\, R_g^{k-1} - \rho^2\, R_g^{k-2} \, ,
\end{equation}
which, upon factoring out $\rho^k$, is the defining relation of the Chebyshev polynomials $T_k(\frac{c_1}{\rho})$ and $U_k(\frac{c_1}{\rho})$ of the first and second kind.
With $R_g^0 = \mathbbm{1}$ and (\ref{eq: R decomp}) it follows that
\begin{equation}
\label{eq: Rg Chebyshev}
    R_g^k = \rho^k\, T_k(\mfrac{c_1}{\rho})\, \mathbbm{1} + \rho^{k-1}\, U_{k-1}(\mfrac{c_1}{\rho})\, \tilde{R}_g \, .
\end{equation}
The right-hand side is a polynomial in $c_1$ and $\rho^2$, so that this expression notably holds for all values of $c_1$ and $c_2$ and 
yields the exact form of all conserved quantities generated along the general recursion sequences,
\begin{equation}
\label{eq: Chebyshev}
    \cG^{(k)} = \rho^k\, T_k(\mfrac{c_1}{\rho})\, \cH_\text{init} + \rho^{k-1}\, U_{k-1}(\mfrac{c_1}{\rho})\, \tilde{\cG} \, , \qquad \nabla \tilde{\cG} = \tilde{R}_g \nabla \cH_\text{init} \, .
\end{equation}
The qualitative behavior of a recursion sequence is determined by the sign of $c_2$. 
\\

\emph{For $c_2 < 0$ (elliptic regime)}, 
we may rewrite $K = \tilde{R}_g/\sqrt{-c_2}$ satisfying $K^2 = -\mathbbm{1}$, and 
$c_1 = \rho\, \cos\theta$, $\sqrt{-c_2} = \rho\, \sin\theta$, 
so that the recursion takes the polar form
\begin{equation}
\label{eq: rec polar}
    R_g^k = \rho^k \left[ \cos(k\theta) \, \mathbbm{1} + \sin(k\theta) \, K \right] \, .
\end{equation}
It acts as a sequence of discrete rotations with angle $\theta$ in $\text{span}(\nabla \cH_\text{init}, K \nabla \cH_\text{init})$. 
For irrational angles, these form an infinite non-repeating sequence of pairwise non-proportional gradients, whose normalized orientations $\nabla \mathcal{G}^{(k)}/\rho^k$ densely fill the projective circle.
Rational angles $\theta = m\pi/N$ on the other hand result in a (projective) closure
\begin{equation}
    \nabla \cG^{(N)} = (-1)^m \rho^N\, \nabla \cH_\text{init}
\end{equation}
and the special case $\rho = \sqrt{c_1^2-c_2}=1$ describes general recursion cycles, structurally similar to those in the minimal cyclic relations (\ref{eq: deg PU recursion}) and (\ref{eq: deg PU recursion 2}), but of  general finite length $N$:
\begin{equation}
    \nabla \cG^{(0)} = \nabla \cH_\text{init} \xrightarrow{R_g} \nabla \cG^{(1)} = \nabla \cG \xrightarrow{R_g} \cdots \xrightarrow{R_g} \nabla \cG^{(N-1)} \xrightarrow{R_g} (-1)^m \nabla \cH_\text{init} \, .
\end{equation} 
\medskip

\emph{For $c_2 > 0$ (hyperbolic regime),}
we instead write $K = \tilde{R}_g/\sqrt{c_2}$, satisfying $K^2 = \mathbbm{1}$, and $R_g$ has the real eigenvalues $c_1 \pm \sqrt{c_2}$. 
If $c_1^2 > c_2$ $(\rho^2>0)$, the recursion takes the form
\begin{equation}\label{eq: rec hyperbolic}
    R_g^k = (\mathrm{sgn}\, c_1)^k \rho^k \left[ \cosh(k\eta)\, \mathbbm{1} + \mathrm{sgn}(c_1) \sinh(k\eta)\, K \right] \, ,
\end{equation}
denoting $\vert c_1 \vert= \rho\, \cosh\eta$ and $\sqrt{c_2}= \rho\, \sinh\eta$.
It generates an infinite non-repeating sequence of pairwise non-proportional gradients $\nabla \cG^{(k)}$, which asymptotically align with $(\mathbbm{1} \pm K)\nabla \cH_\text{init}$.
If $c_1^2 < c_2$ $(\rho^2<0)$, the eigenvalues have opposite signs and, with $\tilde{\rho} = \sqrt{-\rho^2}$, $c_1 = \tilde{\rho}\, \sinh\eta $ and $\sqrt{c_2} = \tilde{\rho}\, \cosh\eta $, the powers alternate as
\begin{align}
\label{eq: rec alternating}
\begin{split}
    R_g^{2k} &= \tilde{\rho}^{2k} \left[ \cosh(2k\eta)\, \mathbbm{1} + \sinh(2k\eta)\, K \right] ,\\
    R_g^{2k+1} &= \tilde{\rho}^{2k+1} \left[ \sinh((2k+1)\eta)\, \mathbbm{1} + \cosh((2k+1)\eta)\, K \right] .
\end{split}
\end{align}
In particular, for $c_1 = 0$ the sequence alternates between $\propto \nabla \cH_\text{init}$ and $\propto K \nabla \cH_\text{init}$ with scaling $c_2^{k/2}$ and reduces to a length-$2$ cycle for $c_2 = 1$. For $c_1^2 = c_2$, the operator $R_g$ is singular and the associated Poisson tensor $J_g$ does not exist.
\medskip

\emph{For $c_2 = 0$ and $\tilde{R}_g \neq 0$ (parabolic regime),}
 $\tilde{R}_g$ is nilpotent and the recursion is of Jordan type,
\begin{equation}\label{eq: rec jordan}
    R_g^k = c_1^k\, \mathbbm{1} + k\, c_1^{k-1}\, \tilde{R}_g \, ,
\end{equation}
in accordance with (\ref{eq: Rg Chebyshev}) at $\rho = |c_1|$. Relative to the scale $c_1^k$ the gradients $\nabla \cG^{(k)}$ grow linearly and align with $\tilde{R}_g \nabla \cH_\text{init}$ without closing into cycles; for $c_1 = 0$ the chain terminates after one step.
\medskip

We note that, since $R_{12}$, $R_{23}$ and $R_{13}$ act as the matrices 
$\bigl(\begin{smallmatrix} 1 & 0 \\ 0 & -1 \end{smallmatrix}\bigr)$, 
$\bigl(\begin{smallmatrix} 0 & 1 \\ 1 & 0 \end{smallmatrix}\bigr)$ and 
$\bigl(\begin{smallmatrix} 0 & -1 \\ 1 & 0 \end{smallmatrix}\bigr)$ respectively
in the $(x,y)$-plane, with conjugate action on the momenta, 
$\text{span}\{\mathbbm{1}, R_{12}, R_{23}, R_{13}\}$ is isomorphic to the algebra of real $2\times 2$ matrices, in which the quadratic relation (\ref{eq: Rg quadratic}) is the Cayley--Hamilton identity with $\text{tr}\, R_g = 2c_1$ and $\det R_g = \rho^2$.
Since (\ref{eq: Rg quadratic}) holds for these real coefficients also when $R_g$ involves $R_{14}$, $R_{24}$ and $R_{34}$, the recursion is in all cases that of a real $2\times 2$ matrix.
For $\rho^2 > 0$, the normalized operator $R_g/\rho$ therefore corresponds to an element of $SL(2,\mathbb{R})$, and the three regimes reproduce the standard classification of such elements as elliptic, parabolic or hyperbolic for $|\text{tr}\, R_g/\rho| = 2|c_1|/\rho$ being smaller than, equal to, or larger than two.
In this context, $U_k(\frac{c_1}{\rho})$ is exactly the character of $R_g/\rho$ in the $(k+1)$-dimensional irreducible representation of $SL(2,\mathbb{R})$~\cite{fulton1991representation}, while $2T_k(\frac{c_1}{\rho}) = \text{tr}\, (R_g/\rho)^k = U_k(\frac{c_1}{\rho}) - U_{k-2}(\frac{c_1}{\rho})$ is a virtual character.
For $\rho^2 < 0$, the corresponding matrix $R_g/\tilde{\rho}$ instead has determinant $-1$ and is orientation reversing. 
Even powers of the operator lie in $SL(2,\mathbb{R})$ and are hyperbolic, or the identity if $c_1 = 0$, while odd powers remain orientation reversing, which is the origin of the alternation in (\ref{eq: rec alternating}).
Across the regimes, the Chebyshev polynomials thus act as the normal modes of the recurrence (\ref{eq: Rg recurrence}): harmonic modes $T_k = \cos(k\theta)$ and $U_{k-1} = \sin(k\theta)/\sin\theta$ in the elliptic regime, and, up to signs, their exponential continuation $\cosh(k\eta)$ and $\sinh(k\eta)/\sinh\eta$ in the hyperbolic regime. In the parabolic regime they capture the constant and the secular mode $k$.
\medskip

As examples, we consider the cases of the primary gradient $\nabla \cH_\text{init}$ being one of the four
gradients $\nabla \cH_1$, $\nabla \cH_2$, $\nabla \cH_3$, or $\nabla \cH_4$.
Using the relations $R_{12}^2= R_{23}^2 = -R_{13}^2=\mathbbm{1}$ and (\ref{eq: rec anticomm}), together with (\ref{eq: R a4}), 
the general recursion operator $R_{g1}$ for the case of $\nabla \cH_\text{init}=\nabla \cH_1$,
$R_{g3}$ for the case of $\nabla \cH_\text{init}=\nabla \cH_3$, and $R_{g4}$ for the case of $\nabla \cH_\text{init}=\nabla \cH_4$ are readily found to be 
\begin{align}
\label{eq: Rg1 Rg3}
\begin{split}
    R_{g1} =& \, 
    \mfrac{
    \nu_1\mathbbm{1} -\nu_2 R_{12} +\nu_3 R_{13} +\nu_4 R_{14}
    }{\nu_1^2-\nu_2^2+\nu_3^2+\nu_4^2}\,
    \,\,\, \to \,\,\,
    c_1 = \mfrac{\nu_1}{\nu_1^2-\nu_2^2+\nu_3^2+\nu_4^2}\,,\,\,
    c_2 = \mfrac{\nu_2^2-\nu_3^2-\nu_4^2}{(\nu_1^2-\nu_2^2+\nu_3^2+\nu_4^2)^2}\, ,
    \\
    R_{g3} =& \,
    \mfrac{
        \nu_3 \mathbbm{1} -\nu_1 R_{13} -\nu_2 R_{23} +\nu_4 R_{34}
    }{\nu_1^2-\nu_2^2+\nu_3^2+\nu_4^2}\,
    \,\,\, \to \,\,\,
    c_1 = \mfrac{\nu_3}{\nu_1^2-\nu_2^2+\nu_3^2+\nu_4^2}\,,\,\,
    c_2 = \mfrac{\nu_2^2-\nu_1^2-\nu_4^2}{(\nu_1^2-\nu_2^2+\nu_3^2+\nu_4^2)^2}\, ,
    \\
    R_{g4} =& \,
    \mfrac{
        \nu_4 \mathbbm{1} -\nu_1 R_{14} -\nu_2 R_{24} -\nu_3 R_{34}
    }{\nu_1^2-\nu_2^2+\nu_3^2+\nu_4^2}\,
    \,\,\, \to \,\,\,
    c_1 = \mfrac{\nu_4}{\nu_1^2-\nu_2^2+\nu_3^2+\nu_4^2}\,,\,\,
    c_2 = \mfrac{\nu_2^2-\nu_1^2-\nu_3^2}{(\nu_1^2-\nu_2^2+\nu_3^2+\nu_4^2)^2}
    \, .
\end{split}
\end{align}
All three cases admit both hyperbolic and elliptic recursion sequences, for $\nu_2^2 \gtrless \nu_3^2+\nu_4^2$, $\nu_2^2 \gtrless \nu_1^2+\nu_4^2$ and $\nu_2^2 \gtrless \nu_1^2+\nu_3^2$, respectively, including in particular the possibility of exact length-$N$ recursion cycles.
In contrast, 
the general recursion operators $R_{g2}$ for the case of $\nabla \cH_\text{init}=\nabla \cH_2$ takes the form 
\begin{equation}
\label{eq: Rg2}
    R_{g2} = \, 
    \mfrac{
    \nu_1 R_{12} -\nu_2 \mathbbm{1} +\nu_3 R_{23} +\nu_4 R_{24}
    }{\nu_1^2-\nu_2^2+\nu_3^2+\nu_4^2}\,
    \,\,\, \to \,\,\,
    c_1 = \mfrac{-\nu_2}{\nu_1^2-\nu_2^2+\nu_3^2+\nu_4^2}\,,\,\,
    c_2 = \mfrac{\nu_1^2+\nu_3^2+\nu_4^2}{(\nu_1^2-\nu_2^2+\nu_3^2+\nu_4^2)^2}\, ,
\end{equation}
excluding any elliptic recursion sequences. 
The special case of the hyperbolic sequence which results in a closed length-$2$ cycle has $c_1 = 0 = \nu_2$ and $c_2 = 1$, that is $\nu_1^2+\nu_3^2+\nu_4^2 = 1$. 
Since $\nu_1, \nu_3, \nu_4 \in \mathbb{R}$, this corresponds to the minimal cycles $\nabla \cH_2 \rightleftarrows \nabla \cH_1$, $\nabla \cH_2 \rightleftarrows \nabla \cH_3$ or $\nabla \cH_2 \rightleftarrows \nabla \cH_4$, up to the symmetries generated by $X_4$, $X_6$ and $X_7$, which leave $\cH_2$ invariant and rotate $\cH_1$, $\cH_3$ and $\cH_4$ into each other: $X_4 \cH_1 = 2\cH_3$, $X_4\cH_3 = -2\cH_1$; $X_6 \cH_3 = 2\cH_4$, $X_6\cH_4 = -2\cH_3$; and $X_7 \cH_4 = 2\cH_1$, $X_7\cH_1 = -2\cH_4$. The length-$2$ cycles $\nabla \cH_2 \rightleftarrows \nu_1 \nabla \cH_1 + \nu_3 \nabla \cH_3 + \nu_4 \nabla \cH_4$ thus form a continuous family on the sphere $\nu_1^2+\nu_3^2+\nu_4^2 = 1$.


\section{Classification of interactions preserving a constant bi-Hamiltonian structure}
\label{s4}

Having identified the superintegrable locus in the two-dimensional representation of the Pais--Uhlenbeck model at equal frequencies, and characterized the structure of its recursion sequences, we now use this structure as the center for deformations.
Specifically, the superintegrable recursion network is perturbed by adding interaction terms to the Hamiltonians $\cH_1, \dots, \cH_4$ while keeping the Poisson structures fixed, corresponding accordingly to deformations of the dynamical flow $\vec{v}$.
Generic interactions break the interconnectedness through the original recursion operators, so that integrability is no longer ensured by the multi-Hamiltonian structure of the free system.
However, by adding a generic polynomial interaction ansatz to one of the Hamiltonians and requiring all or parts of the recursion cycle network to remain intact, we can derive the required structure of interactions induced at the remaining Hamiltonians, if they exist, and thereby restore integrability.
This will allow us to classify interacting integrable systems obtained as deformations of the superintegrable equal-frequency system. 
In this study, we exclusively focus on standard position-dependent interactions, which leave the kinetic terms unchanged.
Moreover, we extend this approach to further identify valid non-perturbative interactions.  
\\


\subsection{Minimal recursion cycles}

We begin by examining the basic structural constituents of the recursion network: the recursion cycle
$\nabla \cH_1 \rightleftarrows \nabla \cH_2$, and subsequently $\nabla \cH_2 \rightleftarrows \nabla \cH_3$ and 
$\nabla \cH_1 \rightarrow \nabla \cH_3\rightarrow -\nabla \cH_1$, before addressing the three cycles through $\nabla \cH_4$.

A general polynomial deformation ansatz of the form 
\begin{equation}
    \cH_1^\text{pert} = \sum_{\substack{i,j\geq 0\\ i+j\leq n}} \Delta_{i,j}\, x^i y^j
\end{equation}
is added to $\cH_1$.
By keeping the Poisson structure intact, the model generates the deformed dynamical flow 
\begin{equation}
    \vec{v}_\text{mod} = J_1 \, \nabla (\cH_1+\cH_1^\text{pert})\, .
\end{equation}
To preserve the cyclic recursion, deformations of $\nabla \cH_2$ are induced,
\begin{equation}
    \nabla (\cH_1+\cH_1^\text{pert}) \,\,
    \begin{matrix} 
        \xrightarrow{\hspace{0.4cm}R_{12}\hspace{0.25cm}} \\[-0.7em] 
        \xleftarrow[\hspace{0.25cm}R_{12}\hspace{0.4cm}]{} 
    \end{matrix}
    \,\, \nabla(\cH_2+\cH_2^\text{pert}) \, , \qquad
    R_{12} = (J_2^{-1}) J_1\, , 
\end{equation}
and $\nabla \cH_2^\text{pert}$ is required to be a total gradient, restricting the general deformation ansatz. 
Specifically, $\nabla \cH_1^\text{pert} = (\partial_x \cH_1^\text{pert}, \partial_y \cH_1^\text{pert}, 0,0)^T$
and thus $\nabla \cH_2^\text{pert} = (\partial_x \cH_1^\text{pert}, -\partial_y \cH_1^\text{pert}, 0,0)^T$.
For $\nabla \cH_2^\text{pert}$ to be a total gradient, its Jacobian matrix must be symmetric
\begin{equation}
    \mfrac{\partial (\nabla \cH_2^\text{pert})_i}{\partial z_j} = 
    \mfrac{\partial (\nabla \cH_2^\text{pert})_j}{\partial z_i}\, , \quad \forall i, j \in \{1,2,3,4\} \, ,
\end{equation}
resulting in the only nontrivial constraint:
\begin{equation}
\label{eq: diff constraint R12}
    \mfrac{\partial^2 \mathcal{H}_1^\text{pert}}{\partial x \,\partial y} = 
    0 \, .
\end{equation}
Thus any perturbations that remain strictly separable keep the cyclic recursion intact
\begin{equation}
\label{eq: R12 deform}
    \cH_1^\text{pert} \equiv \sum_{i=1}^n \Delta_{i,0}\, x^i + \sum_{j=1}^n \Delta_{0,j}\, y^j \, ,
    \qquad 
    \cH_2^\text{pert} \equiv \sum_{i=1}^n \Delta_{i,0}\, x^i - \sum_{j=1}^n \Delta_{0,j}\, y^j
    \, .
\end{equation} 

In the same way, considering the twisted cycle $\nabla \cH_1 \rightarrow \nabla \cH_3\rightarrow -\nabla \cH_1$ with recursion operator $R_{13}$ results in 
$\nabla \cH_3^\text{pert} = (-\partial_y \cH_1^\text{pert}, \partial_x \cH_1^\text{pert}, 0,0)^T$ and thus the constraint
\begin{equation}
\label{eq: diff constraint R13}
    \mfrac{\partial^2 \mathcal{H}_1^\text{pert}}{\partial x^2}+\mfrac{\partial^2 \mathcal{H}_1^\text{pert}}{\partial y^2} = 
    0 \, , 
\end{equation}
that is the perturbation $\mathcal{H}_1^\text{pert}$ must satisfy Laplace's equation. 
For the polynomial ansatz these are exactly the harmonic polynomials, which can be expressed in terms of the original coefficients as 
\begin{align}
\label{eq: R13 deform}
\begin{split}
    &\scalebox{0.98}{$\cH_1^\text{pert} \equiv 
    \sum_{i=1}^n \Bigl[ \Delta_{i,0} \sum_{k=0}^{\lfloor i/2 \rfloor} 
    (-1)^k \binom{i}{2k} x^{i-2k} y^{2k} 
    + \mfrac{\Delta_{i-1,1}}{i} \sum_{k=0}^{\lfloor (i-1)/2 \rfloor} 
    (-1)^k \binom{i}{2k+1} x^{i-1-2k} y^{2k+1} \Bigr]$} \, ,
    \\
    &\scalebox{0.98}{$\cH_3^\text{pert} \equiv 
    \sum_{i=1}^n \Bigl[ \Delta_{i,0} \sum_{k=0}^{\lfloor (i-1)/2 \rfloor} 
    (-1)^k \binom{i}{2k+1} x^{i-1-2k} y^{2k+1} 
    - \mfrac{\Delta_{i-1,1}}{i} \sum_{k=0}^{\lfloor i/2 \rfloor} (-1)^k \binom{i}{2k} x^{i-2k} y^{2k} \Bigr]$}
    \, .
\end{split}
\end{align}
For example, at cubic and quartic order these terms explicitly read
\begin{equation}
    \cH_1^\text{pert} = 
    \Delta_{3,0}(x^3 - 3xy^2) + \Delta_{2,1}(x^2y - \mfrac{1}{3}y^3) +
    \Delta_{4,0}(x^4 - 6x^2y^2 + y^4) + \Delta_{3,1}(x^3y - xy^3)\, .
\end{equation}
Notably, to keep both the $R_{12}$ and the $R_{13}$ recursion cycles intact, the only possible deformations 
are 
\begin{equation}
    \cH_1^\text{pert} \equiv \Delta_{1,0}x + \Delta_{0,1}y + \Delta_{2,0}(x^2 - y^2) \, ,
\end{equation}
which are merely symmetric shifts of the oscillator frequencies, or a shift of the equilibrium point, but no (self-)interactions.   

Finally, making a general ansatz 
\begin{equation}
    \cH_3^\text{pert} = \sum_{\substack{i,j\geq 0\\ i+j\leq n}} \tilde{\Delta}_{i,j}\, x^i y^j
\end{equation}
for the structure of the $\nabla \cH_2 \rightleftarrows \nabla \cH_3$ cycle results in 
$\nabla \cH_2^\text{pert} = (\partial_y \cH_3^\text{pert}, \partial_x \cH_3^\text{pert}, 0,0)^T$ and the constraint
\begin{equation}
\label{eq: diff constraint R23}
    \mfrac{\partial^2 \mathcal{H}_3^\text{pert}}{\partial x^2}-\mfrac{\partial^2 \mathcal{H}_3^\text{pert}}{\partial y^2} = 
    0 \, , 
\end{equation}
in wave equation form. 
For the polynomial ansatz, these deformations are exactly the wave polynomials (hyperbolic harmonic polynomials) having the form
\begin{align}
\label{eq: R23 deform}
\begin{split}
    &\scalebox{1}{$
    \cH_3^\text{pert} = \sum_{i=1}^n \Bigl[ \tilde{\Delta}_{i,0} \sum_{k=0}^{\lfloor i/2 \rfloor} \binom{i}{2k} x^{i-2k} y^{2k} + 
    \mfrac{\tilde{\Delta}_{i-1,1}}{i} \sum_{k=0}^{\lfloor (i-1)/2 \rfloor} \binom{i}{2k+1} x^{i-1-2k} y^{2k+1} \Bigr]
    $} \, ,
    \\
    &\scalebox{1}{$
    \cH_2^\text{pert} = \sum_{i=1}^n \Bigl[ \tilde{\Delta}_{i,0} \sum_{k=0}^{\lfloor (i-1)/2 \rfloor} \binom{i}{2k+1} x^{i-1-2k} y^{2k+1} + 
    \mfrac{\tilde{\Delta}_{i-1,1}}{i} \sum_{k=0}^{\lfloor i/2 \rfloor} \binom{i}{2k} x^{i-2k} y^{2k} \Bigr]
    $}
    \, .
\end{split}
\end{align}
At cubic and quartic order, for example, these terms explicitly read
\begin{equation}
    \cH_3^\text{pert} = 
    \tilde{\Delta}_{3,0}(x^3 + 3xy^2) + \tilde{\Delta}_{2,1}(x^2y + \mfrac{1}{3}y^3)+
    \tilde{\Delta}_{4,0}(x^4 + 6x^2y^2 + y^4) + \tilde{\Delta}_{3,1}(x^3y + xy^3)
    \, .
\end{equation}
Analogous to the previous case, to keep both the $R_{23}$ and the $R_{12}$ recursion cycle intact, the only possible deformations are 
\begin{equation}
\label{eq: R12 R23 matching}
    \cH_1^\text{pert} = \Delta_{1,0}x + \Delta_{0,1}y + \Delta_{2,0}(x^2 - y^2)
\end{equation}
where $\tilde{\Delta}_{0,1} = \Delta_{1,0}$, $\tilde{\Delta}_{1,0} = -\Delta_{0,1}$, and $\tilde{\Delta}_{1,1} = 2\Delta_{2,0}$.
Similarly for the $R_{23}$ and the $R_{13}$ recursion cycle
the only possible deformations are (\ref{eq: R12 R23 matching}) under the same matching condition.
Thus, again, keeping two interlinked recursion cycles intact reduces the possible deformations to trivial cases of at most second-order terms. Consequently, the same also holds for keeping all three of these cycles intact. 

The three remaining minimal cycles pass through $\nabla \cH_4$: $\nabla \cH_1 \rightarrow \nabla \cH_4 \rightarrow -\nabla \cH_1$, $\nabla \cH_2 \rightleftarrows \nabla \cH_4$ and $\nabla \cH_3 \rightarrow \nabla \cH_4 \rightarrow -\nabla \cH_3$.
By (\ref{eq: R a4}), their recursion operators $R_{14}$, $R_{24}$ and $R_{34}$ contain the factor $\Gamma = A^T/\omega$, which exchanges position and momentum components. They thus map the gradient of any position-dependent perturbation into a pure momentum gradient, e.g.
\begin{equation}
\label{eq: R14 deform}
    R_{14} \nabla \cH_1^\text{pert} = \tfrac{1}{\omega}\, (0, 0, -\partial_y \cH_1^\text{pert}, \partial_x \cH_1^\text{pert})^T \, ,
\end{equation}
and likewise in the opposite direction, starting from a perturbation of $\cH_4$.
Since these momentum components depend on $x$ and $y$ only, a symmetric Jacobian requires them to be constant, which restricts the perturbation to linear terms. 
The cycles through $\nabla \cH_4$ thus admit only trivial deformations, and so does any combination including them. Thus all interlinked cycles of the network, and with them the superintegrable structure, admit only the trivial deformations found above.

Overall, the introduction of position-dependent interactions into the Hamiltonian while keeping the Poisson structure unchanged breaks the superintegrability of the system. 
Nevertheless, when preserving only one of the three interlinked cyclic recursions among $\nabla \cH_1$, $\nabla \cH_2$ and $\nabla \cH_3$, three distinct classes of interactions are identified under which the model remains integrable: 
Harmonic polynomial interactions, based on the recursion cycle $\nabla \cH_1 \rightarrow \nabla \cH_3\rightarrow -\nabla \cH_1$, hyperbolic harmonic polynomial interactions, based on the cycle $\nabla \cH_2 \rightleftarrows \nabla \cH_3$, and completely separable interactions for $\nabla \cH_1 \rightleftarrows \nabla \cH_2$.
\\


\subsection{General recursion sequences}
\label{ssec: general sequences}

We may now examine the general recursion structures of the free system identified in Sec.~\ref{s3} as a basis for identifying integrable interactions which preserve a bi-Hamiltonian structure.

One observes, based on the general Chebyshev form (\ref{eq: Chebyshev}) for general recursion sequences, that the requirement for all gradients in the chain to remain total derivatives reduces completely to the constraint of a symmetric Jacobian of the gradient $\tilde{R}_g\, \nabla \cH_\text{init}^\text{pert}$. 
Since, by the assumption of position-dependent interactions, the perturbation depends on $x$ and $y$ only, its position components have to satisfy
\begin{equation}
    \mfrac{\partial}{\partial y} 
    \Bigl[ \tilde{R}_g \nabla \mathcal{H}_\text{init}^\text{pert} \Bigr]_x = 
    \mfrac{\partial}{\partial x} 
    \Bigl[ \tilde{R}_g \nabla \mathcal{H}_\text{init}^\text{pert} \Bigr]_y
     \, ,    
\end{equation}
while its momentum components, which arise only from the $\Gamma$-part of $\tilde{R}_g$ along $R_{14}$, $R_{24}$ and $R_{34}$, cf.\ (\ref{eq: R a4}), have to be constant.
Both conditions can be written in terms of the traceless contribution of the recursion operator and the Hessian as 
\begin{equation}
\label{eq: diff constraint Rgen matrix}
    \tilde{R}_g\, D^2\cH_\text{init}^\text{pert} -  D^2\cH_\text{init}^\text{pert}\, \tilde{R}_g^T = 0\, , 
    \qquad D^2\cH_\text{init}^\text{pert} =  \scalebox{0.9}{$\begin{pmatrix}
        \partial_x^2\cH_\text{init}^\text{pert} & \partial_x \partial_y \cH_\text{init}^\text{pert}  & 0 & 0\\
        \partial_x \partial_y \cH_\text{init}^\text{pert} & \partial_y^2\cH_\text{init}^\text{pert} & 0 & 0 \\
        0 & 0 & 0 & 0 \\
        0 & 0 & 0 & 0 
    \end{pmatrix}$} \, ,
\end{equation}
which generalizes the differential equations (\ref{eq: diff constraint R12}), (\ref{eq: diff constraint R13}) and 
(\ref{eq: diff constraint R23}).

Since the $\Gamma$-part of $\tilde{R}_g$ exchanges position and momentum components, the spatial sector of $\tilde{R}_g$ stems from its components along $R_{12}$, $R_{23}$ and $R_{13}$ alone and can be expressed as the traceless matrix
\begin{equation}
    \tilde{R}_g^{(xy)} = \begin{pmatrix}
        a & b_2 \\
        b_1 & -a
    \end{pmatrix} \, , \qquad \det(\tilde{R}_g^{(xy)}) = -(a^2+b_1 b_2) \, .
\end{equation}
For the position components, (\ref{eq: diff constraint Rgen matrix}) then reduces to
\begin{equation}
\label{eq: Hpert diffconstraint}
    (b_1 \partial_x^2 - 2a\, \partial_x \partial_y - b_2 \partial_y^2) \, \cH_\text{init}^\text{pert} = 0 \, .
\end{equation}
Momentum components of $\tilde{R}_g \nabla \cH_\text{init}^\text{pert}$ arise only from a $J_4$ component in $J_g$ or $J_\text{init}$, that is from a $\Gamma$-part $\gamma_{14} R_{14} + \gamma_{24} R_{24} + \gamma_{34} R_{34}$ of $\tilde{R}_g$.
These components follow from $\partial_x \cH_\text{init}^\text{pert}$ and $\partial_y \cH_\text{init}^\text{pert}$ by a constant $2\times 2$ matrix with determinant $(\gamma_{14}^2 - \gamma_{24}^2 + \gamma_{34}^2)/\omega^2$.
If this matrix is invertible, both derivatives have to be constant, and the perturbation is linear; otherwise, up to a linear term, the perturbation depends on a single coordinate, $\cH_\text{init}^\text{pert} = f(n_x x + n_y y)$, and solves (\ref{eq: Hpert diffconstraint}) whenever $b_1 n_x^2 - 2a\, n_x n_y - b_2 n_y^2 = 0$.
A $J_4$ component thus gives rise to no further interactions, and we may restrict $J_g$ and $J_\text{init}$ to $\text{span}(J_1, J_2, J_3)$ without loss of generality.
Conversely, every solution of (\ref{eq: Hpert diffconstraint}) defines a deformed bi-Hamiltonian pair with $\nabla \cG^\text{pert} = R_g \nabla \cH_\text{init}^\text{pert}$ for any recursion operator $R_g \in \text{span}\{\mathbbm{1}, R_{12}, R_{23}, R_{13}\}$ with spatial sector $\tilde{R}_g^{(xy)}$.

This characterization moreover not only preserves any bi-Hamiltonian structure rooted in the constant Poisson structures $J_1, \dots, J_4$ of the free system, it exhausts all possible interactions with a constant second Poisson structure.
That is, even though a deformed system might in principle possess a new constant Poisson structure that the free system lacks, this cannot occur for genuine (more than quadratic) interactions:
The Poisson tensor $J$ of any bi-Hamiltonian formulation $J_\text{init} \nabla (\cH_\text{init} + \cH_\text{init}^\text{pert}) = \vec{v}_\text{mod} = J \nabla (\cG + \cG^\text{pert})$ has to satisfy the compatibility condition (\ref{eq: J compat}), with
\begin{equation}
    A=\frac{\partial\vec{v}_\text{mod}}{\partial\vec{z}}
    =A_0+J_\text{init}\, D^2\cH_\text{init}^\text{pert}\, ,
\end{equation}
where
\begin{equation}
    A_0=\frac{\partial\vec{v}}{\partial\vec{z}}
    =\begin{pmatrix}
        0 & 0 & 1 & 0\\
        0 & 0 & 0 & -1\\
        -\omega^2 & 0 & 0 & 0\\
        0 & \omega^2 & 0 & 0
    \end{pmatrix}
\end{equation}
denotes the Jacobian of the undeformed equal-frequency flow.
Its position components involve only the kinetic terms and, as for the free system, restrict the off-diagonal sectors of $J$ to those of $\text{span}(J_1, J_2, J_3)$.
Mixed position-momentum components require the diagonal sectors of $J$ to be proportional to those of $J_4$, since any deviation would force the Hessian of the interaction to be constant.
For genuine, more than quadratic, interactions, $J \in \text{span}(J_1, \dots, J_4)$ and the partial differential equation (\ref{eq: Hpert diffconstraint}) thus characterize all possible position-dependent interactions admitting a second Hamiltonian formulation with constant Poisson tensor.
The second Hamiltonians obtained in this way are quadratic in the momenta with constant Killing tensor, so that (\ref{eq: Hpert diffconstraint}) agrees with the classical Bertrand--Darboux condition~\cite{hietarinta1987direct} restricted to constant Killing tensors in indefinite signature, cf.\ \cite{pucacco2007separation}. Beyond a second integral, the present construction provides the compatible constant Poisson structure and the recursion operators that fix the hyperbolic, parabolic and elliptic regimes.

Having established the completeness of the classification of interactions admitting a constant bi-Hamiltonian structure, we now demonstrate the Liouville integrability of the resulting deformed systems.
The two Hamiltonians $\cH=\cH_\text{init}+\cH_\text{init}^\text{pert}$ and $\cG+\cG^\text{pert}$ are conserved and in mutual involution with respect to both Poisson brackets, by the same argument as in (\ref{eq: involution}).
It remains to establish their functional independence.
Using the Jacobian $A_0$ of the undeformed flow introduced above, we may write
\begin{equation}
    \nabla\cH=J_\text{init}^{-1}A_0\,\vec{z}+\nabla\cH_\text{init}^\text{pert}\, .
\end{equation}
Suppose that the gradients of the two deformed Hamiltonians are linearly dependent on an open subset of phase space.
The recursion relation then implies $R_g\nabla\cH=\mu\nabla\cH$, where $\mu$ is locally constant wherever $\nabla\cH\neq0$, being an eigenvalue of the constant operator $R_g$.
Since the interactions are exclusively position-dependent, differentiation with respect to the momenta yields
\begin{equation}
    (R_g-\mu\mathbbm{1})\,J_\text{init}^{-1}A_0\,\mathbf{e}_{p_i}=0\, ,\qquad i\in\{x,y\}\, ,
\end{equation}
where $\mathbf{e}_{p_i}$ are the corresponding canonical basis vectors.
Thus $R_g$ acts as a scalar on the two-dimensional subspace $\mathcal{W}=J_\text{init}^{-1}\,\text{span}\{\mathbf{e}_x,\mathbf{e}_y\}$.
Since $R_g$ commutes with $A_0^T$, it acts as the same scalar on $A_0^T\mathcal{W}$.
Moreover, the relation $A_0^TJ_\text{init}^{-1}=-J_\text{init}^{-1}A_0$, following from (\ref{eq: J compat}) for the undeformed flow, implies
\begin{equation}
    A_0^T\mathcal{W}=J_\text{init}^{-1}\,\text{span}\{\mathbf{e}_{p_x},\mathbf{e}_{p_y}\}
\end{equation}
for $\omega\neq0$, so that $\mathcal{W}\oplus A_0^T\mathcal{W}=\mathbb{R}^4$.
Consequently, $R_g=\mu\mathbbm{1}$, in contradiction with the assumption of a nontrivial recursion operator.
The two deformed Hamiltonians are therefore functionally independent on an open dense subset of phase space, establishing Liouville integrability for all admissible position-dependent deformations associated with a nontrivial recursion operator.


\subsection{Hyperbolic, parabolic, and elliptic regimes}
\label{ssec: classification}

The classification of all position-dependent interactions which preserve a constant bi-Hamiltonian structure rests on the differential operator of (\ref{eq: Hpert diffconstraint}), which is fixed entirely by the recursion operator. It factors into the form
\begin{equation}
\label{eq: PDE factor}
    b_1 ( \partial_x - \lambda_1 \partial_y ) ( \partial_x - \lambda_2 \partial_y )
\end{equation}
with $\lambda_{1,2}$ being the solutions of the characteristic equation 
\begin{equation}
\label{eq: char eq}
    b_1 \lambda^2 - 2a \lambda - b_2 = 0 \, ,
    \quad 
    \lambda_{1,2}= \frac{a \pm \sqrt{\Omega}}{b_1}
    \, ,
\end{equation}
where the discriminant $\Omega$ corresponds exactly to the negative of the determinant of the recursion operator contribution $\tilde{R}_g^{(xy)}$:
\begin{equation}\label{eq: discriminant}
    \Omega = a^2+b_1b_2 = -\det(\tilde{R}_g^{(xy)})\, = c_2\, , \qquad
    \text{or} \quad
    (\tilde{R}_g^{(xy)})^2 = \Omega \, \mathbbm{1}_2 = c_2 \, \mathbbm{1}_2\, .
\end{equation}
In line with the hyperbolic, parabolic and elliptic recursion sequences of Sec.~\ref{s3}, $\tilde{R}_g^{(xy)}$ thus determines the nature of the solutions,
\begin{equation}
\label{eq: gen solutions}
    \cH_\text{init}^\text{pert} = 
    \begin{cases}
        f_1(y + \lambda_1 x) + f_2(y + \lambda_2 x) \, , & \Omega > 0 \, , \\
        f_1(y + \lambda x) + x\, f_2(y + \lambda x) \, , & \Omega = 0 \, , \\
        \text{Re}\, F\bigl(y + (\xi + i\chi) x\bigr) \, , & \Omega < 0 \, ,
    \end{cases}
\end{equation}
with arbitrary real functions $f_{1,2}$ and holomorphic $F$. We first discuss the polynomial cases.
\medskip

\emph{For $\Omega>0$ (hyperbolic regime),} 
the roots $\lambda_{1,2}$ are entirely real and the differential operator (\ref{eq: PDE factor}) is a product of two real first-order operators which, for the case of polynomial interactions, generate exactly the wave polynomials 
\begin{equation}
\label{eq: gen wave poly}
    \cH_\text{init}^\text{pert} 
    = (y + \lambda_{1,2}\, x)^k 
    = \sum_{j=0}^k \binom{k}{j} \lambda_{1,2}^j\, x^j y^{k-j} \, .
\end{equation}
For $b_1 = 0$, where $\Omega = a^2 > 0$, the operator instead factors as $-\partial_y (2a\, \partial_x + b_2\, \partial_y)$, with general solution $\cH_\text{init}^\text{pert} = f_1(x) + f_2(b_2 x - 2a y)$, corresponding to the limit $\lambda_1 \to -b_2/(2a)$, $\lambda_2 \to \infty$. 
For $b_2 = 0$, this is the $R_{12}$ recursion cycle with the separable interactions $x^k$ and $y^k$ of (\ref{eq: R12 deform}).
\medskip

\emph{For the special case $\Omega=0$ (parabolic regime),}  
the operator $\tilde{R}_g^{(xy)}$ becomes nilpotent, the roots $\lambda_{1,2}$ degenerate, $\lambda = a/b_1$, and the differential equation factors into the square form
\begin{equation}
    b_1 ( \partial_x - \lambda \partial_y )^2 \, \cH_\text{init}^\text{pert} = 0 
    \quad \to \quad
    \partial_v^2 \mathcal{H}_\text{init}^\text{pert} = 0\, , \quad \text{for}\quad u = y + \lambda x\, , v = x 
    \, .
\end{equation}
Accordingly the deformations $\mathcal{H}_\text{init}^\text{pert}$ which preserve the recursion have the general structure 
\begin{equation}
    \mathcal{H}_\text{init}^\text{pert} = f_1(y + \lambda x) + x \, f_2(y + \lambda x) \, ,
\end{equation}
which for the case of polynomial interactions becomes
\begin{align}
\begin{split}
    &\mathcal{H}_\text{init}^\text{pert} =
    (y + \lambda x)^k = \sum_{j=0}^k \binom{k}{j} \lambda^j x^j y^{k-j}\, , \\
    &\mathcal{H}_\text{init}^\text{pert} = 
    x (y + \lambda x)^{k-1} = \sum_{j=0}^{k-1} \binom{k-1}{j} \lambda^j x^{j+1} y^{k-1-j} \, .
\end{split}\label{eq: jordan poly}
\end{align}
For $b_1 = 0$, the condition $\Omega = 0$ implies $a = 0$, and the equation reduces instead to $\partial_y^2 \cH_\text{init}^\text{pert} = 0$ with the roles of $x$ and $y$ interchanged, $\cH_\text{init}^\text{pert} = f_1(x) + y\, f_2(x)$.
\medskip

\emph{For $\Omega<0$ (elliptic regime)} 
on the other hand, the roots form a complex conjugate pair
\begin{equation}
    \lambda_{1,2} = \xi \pm i \, \chi \, , \qquad 
    \xi = \mfrac{a}{b_1}\, , \,\,\,
    \chi = \frac{\sqrt{-\Omega}}{b_1} \, ,
\end{equation}
and the general polynomial interactions are related to $[ y + (\xi + i \chi) x ]^k $.
The differential equation is satisfied for the real and imaginary parts of this expression independently, generating the real harmonic polynomials as physical deformations
\begin{align}
\label{eq: gen harm poly}
\begin{split}
    &\cH_\text{init}^\text{pert} 
    = \text{Re}([ y + (\xi + i \chi) x ]^k)
    = \sum_{l=0}^{\lfloor k/2 \rfloor} (-1)^l \binom{k}{2l} (y + \xi x)^{k-2l} (\chi x)^{2l} \, , \\ 
    &\cH_\text{init}^\text{pert} 
    = \text{Im}([ y + (\xi + i \chi) x ]^k)
    = \sum_{l=0}^{\lfloor (k-1)/2 \rfloor} (-1)^l \binom{k}{2l+1} (y + \xi x)^{k-2l-1} (\chi x)^{2l+1} \, .
\end{split}
\end{align}
A notable special case arises for $\xi = -\frac{1}{2}$ and $\chi = \pm\frac{\sqrt{3}}{2}$, 
i.e. $\xi + i\chi = \mathrm{e}^{\pm 2\pi i/3}$,
for which (\ref{eq: Hpert diffconstraint}) reduces to $(\partial_x^2 + \partial_x\partial_y + \partial_y^2)\, \cH_\text{init}^\text{pert} = 0$. 
It is realized, for instance, by $\tilde{R}_g = R_{12} - 2R_{13}$, with $a = 1$, $b_1 = -2$, $b_2 = 2$ and $\Omega = c_2 =-3$. 
The resulting polynomial interactions to quartic order are of the form 
\begin{equation}
    [x^2 y - x y^2]\, , \quad [x^3 - 3 x y^2 + y^3] \, , \quad 
    [x^3 y - \mfrac{3}{2} x^2 y^2 + \mfrac{1}{4} y^4] \, , \quad 
    [x^4 - 6 x^2 y^2 + 4 x y^3]\, .
\end{equation} 
This special case is precisely the integrable curl-force Hamiltonian system discussed in Appendix~A of \cite{felski2026curl}, for $\cH_\text{init} = \cH_1$. 
Its two Hamiltonian formulations are related by the recursion operator $R_g = R_{12} - 2R_{13}$ and the second Hamiltonian follows from $\nabla \cG = R_g \nabla \cH_1$. 
The compatibility conditions (A.1) of \cite{felski2026curl} are exactly the relation $\nabla \cG^\text{pert} = R_g \nabla \cH_1^\text{pert}$ for the spatial sector $\tilde{R}_g^{(xy)} = \bigl(\begin{smallmatrix} 1 & 2 \\ -2 & -1 \end{smallmatrix}\bigr)$, together with its integrability condition (\ref{eq: Hpert diffconstraint}), and the polynomial solutions constructed there up to quartic order are the real and imaginary parts (\ref{eq: gen harm poly}) of $(y + \mathrm{e}^{2\pi i/3} x)^k$ for $k \leq 4$. 
With $c_1 = 0$ and having $c_2 = -3$, this system has an elliptic recursion with $\theta = \frac{\pi}{2}$ and $R_g^2 = -3\,\mathbbm{1}$, as for the twisted minimal cycle (\ref{eq: deg PU recursion 2}).
The present construction generalizes this example fully: the system of \cite{felski2026curl} corresponds to a single recursion operator and a polynomial truncation, whereas (\ref{eq: Hpert diffconstraint}) holds for every recursion operator of the free system and characterizes all position-dependent interactions with a constant second Poisson structure, including non-polynomial interactions and the hyperbolic and parabolic regimes.


\subsection{Non-polynomial interactions}
\label{ssec: nonpoly}

In general, the structure of the interactions is determined simply by the nature of the differential equation (\ref{eq: Hpert diffconstraint}) and the factorization (\ref{eq: PDE factor}) of its differential operator.
Beyond polynomial interactions, other classes of non-perturbative interactions are readily obtained.

\emph{In the hyperbolic case,} the resulting differential equation, consisting of two real linear differential operator factors, is solved through d'Alembert's formula by any pair of twice-differentiable single-variable functions $f_1$, $f_2$:
\begin{equation}
    \cH_\text{init}^\text{pert} = f_1(y + \lambda_1 x) + f_2(y + \lambda_2 x) \, .
\end{equation}
Well-known examples include the exponential-type interactions
\begin{equation}
\label{eq: toda IA}
    \cH_\text{init}^\text{pert} = 
    g_1\, e^{\kappa_1(y + \lambda_1 x)} + g_2\, e^{\kappa_2(y + \lambda_2 x)} \, . 
\end{equation}

\emph{In the elliptic case,} the solutions of the resulting differential equation are the real and imaginary parts of any arbitrary analytic function in the coordinate $u=y + (\xi + i \chi) x$,
\begin{equation}
    \cH_\text{init}^\text{pert} = g_1 \,\text{Re}[F(u)] + g_2 \,\text{Im}[F(u)] \, .
\end{equation}
Examples include for instance harmonic exponential interactions from $F(u) = \mathrm{e}^{\kappa u}$,
\begin{equation}
\label{eq: harm exp IA}
    \cH_\text{init}^\text{pert}
    = 
    g_1 \,e^{\kappa (y + \xi x)} \cos(\kappa \chi x)
    +
    g_2 \,e^{\kappa (y + \xi x)} \sin(\kappa \chi x)
     \, .
\end{equation}

\emph{In the parabolic case,} the general solution (\ref{eq: gen solutions}) contains, besides an arbitrary function $f_1(y + \lambda x)$ of the single characteristic coordinate, a contribution that is linear in the coordinate $x$. This contribution arises as the confluent limit of the hyperbolic or elliptic solutions when the two characteristic roots coincide, since $x\, f'(y + \lambda x) = \partial_\lambda f(y + \lambda x)$. As such, each of the above examples has a parabolic counterpart.  For instance
\begin{equation}
    \cH_\text{init}^\text{pert} = g_1\, e^{\kappa (y + \lambda x)} + g_2\, x\, e^{\kappa (y + \lambda x)} \, .
\end{equation}
The second contribution is generically unbounded along the characteristic lines $y + \lambda x = \text{const}$.


\section{Higher time-derivative formulation}
\label{s5}

With exact general conditions for the existence of interacting bi-Hamiltonian deformations of the two-dimensional representation of the Pais--Uhlenbeck model established, we now examine how these interactions can be related back to a genuine single-variable higher time-derivative formulation.


\subsection{Higher time-derivative dynamical equations}

For the standard two-dimensional representation of the Pais--Uhlenbeck oscillator at frequencies $\omega_1$ and $\omega_2$, see Sec.~\ref{s2}, this connection is established~\cite{felski2026lie, fring2025quantisations} by considering the higher time-derivative variable
\begin{equation}
    q(t) = x(t) + y(t)\, .
\end{equation}
The two independent equations of motion 
\begin{equation}
\label{eq: 2D eom}
    \ddot{x} + \omega_1^2 x = 0 
    \qquad \text{and} \qquad
    \ddot{y} + \omega_2^2 y = 0 
\end{equation}
associated with (\ref{eq: flow v}) then relate
\begin{equation}
\label{eq: qxy trafo}
    \ddot{q} = \ddot{x} +\ddot{y} = -\omega_1^2 x- \omega_2^2 y \quad \to \quad
    \begin{pmatrix}
        q \\ \ddot{q}
    \end{pmatrix}  = \begin{pmatrix}
        1  & 1 \\
        -\omega_1^2 & -\omega_2^2
    \end{pmatrix}\, 
    \begin{pmatrix}
    x \\ y
    \end{pmatrix} \, .
\end{equation}
For $\omega_1^2-\omega_2^2 \neq 0$ this transformation is invertible,
\begin{equation}
    x = \mfrac{\ddot{q} + \omega_2^2 q}{\omega_2^2 - \omega_1^2}, 
    \qquad 
    y = \mfrac{\ddot{q} + \omega_1^2 q}{\omega_1^2 - \omega_2^2} \, ,
\end{equation} 
and (\ref{eq: 2D eom}) result in the fourth-order equation (\ref{eq: PU eom}):
\begin{equation}
    q^{(4)}+ \alpha\, \ddot{q} +\beta\, q = 0 \, , \qquad 
    \alpha = \omega_1^2+\omega_2^2\,, \quad \beta = \omega_1^2\, \omega_2^2\, .
\end{equation}
In the superintegrable limit of degenerate frequencies $\omega_1=\omega_2 = \omega$, the invertibility of the transformation (\ref{eq: qxy trafo}) breaks down~\cite{mannheim2005dirac, bolonek2006comment, smilga2009comments}, however, and the connection to a single-variable higher time-derivative model changes. 

Upon deforming the two-dimensional equal-frequency representation of the 
Pais--Uhlenbeck model as detailed in the previous section, that is by adding $\cH_\text{init}^\text{pert}$ to $\cH_\text{init} = \cH_1$ under the Poisson tensor $J_1$, the equations of motion change to include the forces
\begin{equation}
\label{eq: eom xy pert}
    \ddot{x} + \omega^2 x = -\mfrac{\partial \cH_\text{init}^\text{pert}(x,y)}{\partial x} 
    \qquad \text{and} \qquad
    \ddot{y} + \omega^2 y = \mfrac{\partial \cH_\text{init}^\text{pert}(x,y)}{\partial y} \, .
\end{equation}
To keep aligned with the standard Pais--Uhlenbeck approach, we again introduce $q = x+y$, as well as a complementary variable
\begin{equation}
    \sigma(t) = x(t)-y(t) \, ,
\end{equation}
in terms of which the dynamical equations simply become
\begin{equation}
\label{eq: eom qsigma}
    \ddot{q} + \omega^2 q = -2\mfrac{\partial \cH_\text{init}^\text{pert}(q,\sigma)}{\partial \sigma} 
    \qquad \text{and} \qquad
    \ddot{\sigma} + \omega^2 \sigma = -2\mfrac{\partial \cH_\text{init}^\text{pert}(q,\sigma)}{\partial q}
    \, . 
\end{equation}
At the same time, since for $\cH_\text{init} = \cH_1$ the recursion operators take the form $R_{g1}$ in (\ref{eq: Rg1 Rg3}), one has $b_2 = -b_1$, and the differential constraint on the deformations $\cH_\text{init}^\text{pert}$ in (\ref{eq: Hpert diffconstraint}) becomes
\begin{equation}
\label{eq: constraint qsigma}
    (b_1 - a)\mfrac{\partial^2 \cH_\text{init}^\text{pert}(q,\sigma)}{\partial q^2} + 
    (b_1 + a)\mfrac{\partial^2 \cH_\text{init}^\text{pert}(q,\sigma)}{\partial \sigma^2} = 0 \, ,
\end{equation}
with $\Omega = -(b_1-a)(b_1+a)$ and the characteristic roots satisfying $\lambda_1 \lambda_2 = 1$.

We note that if $\partial^2 \cH_\text{init}^\text{pert}(q,\sigma)/\partial \sigma^2 = 0$, the first equation of motion in (\ref{eq: eom qsigma}) does not depend on $\sigma$. 
For $\Omega \neq0$, the constraint (\ref{eq: constraint qsigma}) then also requires that $\partial^2 \cH_\text{init}^\text{pert}/\partial q^2 = 0$, and the deformation is at most a quadratic polynomial and not a non-trivial interaction. 
In the parabolic regime, $\Omega=0$, with $a = +b_1$, that is $\lambda = +1$, the constraint (\ref{eq: constraint qsigma}) instead enforces $\partial^2 \cH_\text{init}^\text{pert}/\partial \sigma^2 = 0$ for any deformation, $\cH_\text{init}^\text{pert} = f_1(q) + \sigma f_2(q)$, cf.\ \cite{damour2022dynamical}. Then $q$ obeys the closed second-order equation $\ddot{q} + \omega^2 q = -2 f_2(q)$ and the interaction acts on $q$ without producing a higher time-derivative formulation. 
In the parabolic regime with $a = -b_1$, that is $\lambda = -1$, the constraint instead enforces $\partial^2 \cH_\text{init}^\text{pert}/\partial q^2 = 0$, i.e. $\cH_\text{init}^\text{pert} = f_1(\sigma) + q f_2(\sigma)$, which generally couples $q$ to $\sigma$.
Thus, all cases of interest to us satisfy
\begin{equation}
    \mfrac{\partial^2 \cH_\text{init}^\text{pert}(q,\sigma)}{\partial \sigma^2} \neq 0
\label{eq: invertibility}
\end{equation}
and the first equation of motion in (\ref{eq: eom qsigma}) is generally invertible
\begin{equation}
    \sigma = \Phi(q, \ddot{q}) \, .
\label{eq: Phi inversion}
\end{equation}

Substituting this into the second equation of motion results in a general fourth-order higher time-derivative master equation 
\begin{equation}
\label{eq: master}
    (\mfrac{d^2}{dt^2} + \omega^2)\, \Phi(q, \ddot{q}) 
    = -2 \, \mathcal{H}_{q}\, , 
    \qquad
    \mathcal{H}_{q} = \mfrac{\partial \mathcal{H}_\text{init}^\text{pert}(q, \sigma)}{\partial q} \left.\right\vert{}_{\sigma = \Phi(q, \ddot{q})} \, .
\end{equation}
This may be further rewritten using that 
\begin{equation}
    \mfrac{d^2}{dt^2}\Phi(q, \ddot{q}) = 
    \mfrac{\partial \Phi}{\partial \ddot{q}}\ddddot{q} + 
    \mfrac{\partial^2 \Phi}{\partial \ddot{q}^2}\dddot{q}^2 + 
    2\mfrac{\partial^2 \Phi}{\partial q \partial \ddot{q}}\dot{q}\dddot{q} + 
    \mfrac{\partial^2 \Phi}{\partial q^2}\dot{q}^2 + 
    \mfrac{\partial \Phi}{\partial q}\ddot{q}
\end{equation}
and, by differentiating the first equation in (\ref{eq: eom qsigma}),
\begin{equation}
\label{eq: dPHid ddq}
    \mfrac{\partial \Phi}{\partial \ddot{q}} = 
    -1/\bigl(2 \cH_{\sigma\sigma}\bigr)
    \,, \quad 
    \mfrac{\partial \Phi}{\partial q} = 
    -\bigl(\omega^2 + 2 \cH_{q\sigma}\bigr)/\bigl(2 \cH_{\sigma\sigma}\bigr)
\end{equation}
where 
\begin{equation}
    \cH_{\sigma\sigma} = \mfrac{\partial^2\cH_\text{init}^\text{pert}}{\partial \sigma^2}
    \left.\right\vert{}_{\sigma = \Phi(q, \ddot{q})} \, , 
    \qquad 
    \cH_{q\sigma} = \mfrac{\partial^2\cH_\text{init}^\text{pert}}{\partial q\, \partial \sigma}
    \left.\right\vert{}_{\sigma = \Phi(q, \ddot{q})} \, ,
\end{equation}
resulting in the explicit fourth-order form 
\begin{equation}
    q^{(4)} 
    - 2\cH_{\sigma\sigma} 
    \bigl[ 
        \mfrac{\partial^2 \Phi}{\partial \ddot{q}^2}\dddot{q}^2 
        + 2\mfrac{\partial^2 \Phi}{\partial q\, \partial \ddot{q}}\, \dot{q}\dddot{q} 
        + \mfrac{\partial^2 \Phi}{\partial q^2}\dot{q}^2 + 
        \mfrac{\partial \Phi}{\partial q}\ddot{q} + 
        \omega^2 \Phi 
    \bigr] 
    - 4 \mathcal{H}_{\sigma\sigma} \mathcal{H}_{q}
    =0 \, .
\end{equation}
The higher time-derivative master equation (\ref{eq: master}) also admits a direct Lagrangian formulation.
The Lagrangian associated with the canonical Hamiltonian formulation of (\ref{eq: eom qsigma}) reads
\begin{equation}
    \mathcal{L}(q,\sigma,\dot{q},\dot{\sigma})
    =\mfrac{1}{2}\dot{q}\dot{\sigma}
    -\mfrac{\omega^2}{2}q\sigma
    -\cH_\text{init}^\text{pert}(q,\sigma)\, .
\end{equation}
Integrating by parts renders $\sigma$ an auxiliary variable, which can be eliminated by means of (\ref{eq: Phi inversion}).
Up to a total time derivative, we thus obtain the higher time-derivative Lagrangian
\begin{equation}
\label{eq: L HD}
    \mathcal{L}_\text{HD}(q,\ddot{q})
    =-\mfrac{1}{2}\Phi(q,\ddot{q})\bigl(\ddot{q}+\omega^2q\bigr)
    -\cH_\text{init}^\text{pert}\bigl(q,\Phi(q,\ddot{q})\bigr)\, ,
\end{equation}
whose Euler--Lagrange equation is precisely the master equation (\ref{eq: master}).
Moreover, using (\ref{eq: dPHid ddq}), we find
\begin{equation}
    \mfrac{\partial^2\mathcal{L}_\text{HD}}{\partial\ddot{q}^2}
    =-\mfrac{1}{2}\mfrac{\partial\Phi}{\partial\ddot{q}}
    =\mfrac{1}{4\cH_{\sigma\sigma}}\, .
\end{equation}
Hence the invertibility condition (\ref{eq: invertibility}) also ensures the non-degeneracy of the higher time-derivative Lagrangian on each regular branch of the inversion.

We note that for $\cH_{\sigma\sigma} \to 0$ the existence of a closed higher time-derivative formulation breaks down. This can be identified with a caustic, since $\frac{\partial \ddot{q}}{\partial \sigma} = -2\cH_{\sigma\sigma} \to 0$ and thus the inverse map $\ddot{q} \mapsto \sigma = \Phi(q,\ddot{q})$, $\frac{\partial \Phi}{\partial \ddot{q}} \to \infty$ becomes singular. 
For non-trivial interactions, $\cH_{\sigma\sigma}$ vanishes on codimension-one loci in phase space, at which different branches of the inversion $\Phi$ meet. The higher time-derivative formulation thus holds on each region bounded by these loci, in particular in a neighborhood of the equilibrium whenever $\cH_{\sigma\sigma}(0,0) \neq 0$. Only if $\cH_{\sigma\sigma}$ vanishes identically does the formulation break down altogether, which, as described above, corresponds to trivial deformations or to the decoupled parabolic case with $\lambda = +1$.

Moreover, examining the simple illustrative case of small amplitude behavior near the equilibrium point at $(q,\sigma)=(0,0)$,
\begin{equation}\label{eq: quadratic approx}
    \cH_\text{init}^\text{pert}(q, \sigma) \approx \mfrac{1}{2} A\, q^2 + B \, q \sigma + \mfrac{1}{2} C\, \sigma^2  \, , \quad C\neq0\, ,
\end{equation}
one finds a locally strictly linear inversion 
\begin{equation}
    \sigma = \Phi(q, \ddot{q}) = -\mfrac{\ddot{q} + (\omega^2 + 2B)\, q}{2C}
\end{equation}
and the associated higher time-derivative formulation has the standard Pais--Uhlenbeck form 
\begin{equation}\label{eq: linear PU}
    q^{(4)} + 2(\omega^2 + 2B)\,\ddot{q} + \bigl[ (\omega^2 + 2B)^2 - 4AC \bigr]\, q = 0
\end{equation}
with effective frequencies $\omega^2_{1,2} = \omega^2 + 2B \pm 2\sqrt{AC}$, which are positive, and hence correspond to real frequencies, provided $\omega^2 + 2B > 2\sqrt{|AC|}$, as is the case for sufficiently weak interactions. 
Since the constraint (\ref{eq: constraint qsigma}) requires $(b_1 - a) A + (b_1 + a) C = 0$, the product $AC$ has the same sign as $\Omega$. 
In the hyperbolic regime ($\Omega>0$), the linear approximation of a non-trivial interaction thus effectively lifts the frequency degeneracy of the superintegrable locus, while in the parabolic regime ($\Omega=0$) it turns it into the Jordan-type degeneracy $(\frac{d^2}{dt^2} + \omega^2 + 2B)^2 q = 0$ with its secular solutions, and in the elliptic regime ($\Omega<0$) it produces a complex conjugate pair of frequencies.

This illustrates in simple terms how the interactions resolve the noninvertibility of the equal-frequency limit. 
For the free two-dimensional representation, the invertibility of (\ref{eq: qxy trafo}) relies on distinct frequencies. At $\omega_1 = \omega_2$ the variable $q = x + y$ obeys the second-order equation $(\frac{d^2}{dt^2} + \omega^2) q = 0$ of two identical oscillators, rather than the degenerate Pais--Uhlenbeck equation $(\frac{d^2}{dt^2} + \omega^2)^2 q = 0$ with its secular solutions. 
In the deformed system, invertibility is instead provided by the coupling $C \neq 0$ of $q$ to $\sigma$, irrespective of the frequencies. 
Writing the linearized dynamical equations as 
\begin{equation}
\label{eq: linearized qsigma}
    (\mfrac{d^2}{dt^2} + \omega^2 + 2B)\, q = -2C \sigma \, , \qquad 
    (\mfrac{d^2}{dt^2} + \omega^2 + 2B)\, \sigma = -2A q \, ,
\end{equation}
the interaction couples the two equal-frequency modes with the eigenvalues $\pm \sqrt{AC}$, which are either real and distinct, degenerate, or complex conjugate. 
In the parabolic regime, where $A = 0$, this coupling is nilpotent: $\sigma$ oscillates freely with the shifted frequency and resonantly drives $q$, which is precisely the Jordan structure of the degenerate Pais--Uhlenbeck equation. 
While the secular solutions can thus not be obtained as a limit of the free two-dimensional representation, they are generated by the nilpotent interaction; the simplest such deformation, $\cH_\text{init}^\text{pert} = \frac{1}{2} C \sigma^2$, yields exactly $(\frac{d^2}{dt^2} + \omega^2)^2 q = 0$.
For this deformation, the higher time-derivative Lagrangian (\ref{eq: L HD}) reduces to
\begin{equation}
    \mathcal{L}_\text{HD}
    =\mfrac{1}{8C}\bigl(\ddot{q}+\omega^2q\bigr)^2 ,
\end{equation}
which, up to an overall normalization and a total time derivative, coincides with the standard Lagrangian of the degenerate Pais--Uhlenbeck oscillator.

Overall, at the level of the linearized dynamics, the classification of the interactions in Sec.~\ref{s4} thus maps directly onto the three regimes of the Pais--Uhlenbeck equation with distinct real, degenerate, and complex conjugate frequencies, of which the latter two are not accessible from the free two-dimensional representation with real coordinates; they are however realized here by real interacting systems with an invertible map to the higher time-derivative variable.
\\


\subsection{Higher time-derivative Hamiltonians}

Having generally classified a single-variable higher time-derivative formulation of the dynamical equation for the bi-Hamiltonian deformations of the superintegrable equal-frequency system, we now turn to the bi-Hamiltonian formulation of these dynamics in terms of the genuine higher time-derivative variables $q, \dot{q}, \ddot{q},\dddot{q}$.
While the existence of a higher time-derivative dynamical equation does not generally imply the existence of an equivalent bi-Hamiltonian structure, the deformation construction considered here does ensure that such a formulation can be found. 

Concretely, we start from a bi-Hamiltonian deformation of the canonical formulation $\cH_\text{init}=\cH_1$, $J_\text{init}=J_1$, with the second Hamiltonian formulation constructed as in Sec.~\ref{s4}:
\begin{equation}
    \cH_\text{init}(\vec{z})+\cH_\text{init}^\text{pert}(\vec{z})\, , \quad 
    J_\text{init} 
    \qquad \text{and} \qquad
    \cG(\vec{z})+\cG^\text{pert}(\vec{z})\, , \quad
    J_{g} = J_\text{init}\, R_g^{-1} 
\end{equation}
where $\nabla \cG = R_g \nabla \cH_\text{init}$, $\nabla \cG^\text{pert} = R_g \nabla \cH_\text{init}^\text{pert}$, and $\vec{z}= (x,y,p_x,p_y)$.
Then consider the previous reparametrization: 
\begin{equation}
    x = \mfrac{1}{2}(q + \sigma)
    \, , \qquad 
    y = \mfrac{1}{2}(q - \sigma)
    \, , \qquad \text{with} \quad 
    \sigma  = \Phi(q, \ddot{q})\, ,
\end{equation}
and, using $\dot{x} = p_x$ and $\dot{y} = -p_y$, so that $\dot{q} = p_x - p_y$ and $\dot{\sigma} = p_x + p_y$,
\begin{equation}
    p_x = p_\sigma + p_q
    \, , \qquad
    p_y = p_q - p_\sigma \, , \qquad \text{with} \quad
    p_\sigma = \mfrac{1}{2} \dot{q}\, , \quad 
    p_q = \mfrac{1}{2} \dot{\sigma} = \mfrac{1}{2} \bigl(
    \mfrac{\partial \Phi}{\partial q}\, \dot{q} + \mfrac{\partial \Phi}{\partial \ddot{q}}\, \dddot{q}
    \bigr)\, .
\end{equation}
Under the corresponding coordinate transformation 
\begin{equation}
\begin{alignedat}{2}
\label{eq: coord trafo}
   &x \to \mfrac{1}{2} [ q + \Phi(q, \ddot{q}) ] \, , \,\,\,
   &&y \to \mfrac{1}{2} [ q - \Phi(q, \ddot{q}) ]  \, , \\
   &p_x \to \mfrac{1}{2} \dot{q} + \mfrac{1}{2} [ \mfrac{\partial \Phi}{\partial q}\dot{q} + \mfrac{\partial \Phi}{\partial \ddot{q}}\dddot{q} ] \, , \qquad
   &&p_y \to -\mfrac{1}{2}\dot{q} + \mfrac{1}{2} [ \mfrac{\partial \Phi}{\partial q}\dot{q} + \mfrac{\partial \Phi}{\partial \ddot{q}}\dddot{q} ] \, ,
\end{alignedat}
\end{equation}
the Poisson formulation of the two-dimensional dynamical equation transforms to the single-variable higher time-derivative flow as 
\begin{align}
\begin{split}
    \mfrac{d \vec{z}}{dt} &= J_\text{init}\, \nabla_{\vec{z}}\, [\cH_\text{init}(\vec{z})+\cH_\text{init}^\text{pert}(\vec{z})] 
    = J_g \, \nabla_{\vec{z}} \, [\cG(\vec{z}) +\cG^\text{pert}(\vec{z})] \\
    \to  \quad M^{-1} \, \mfrac{d \vec{q}}{dt} &= 
    J_\text{init} \, M^T \, \nabla _{\vec{q}} [\cH_\text{init}(\vec{q})+\cH_\text{init}^\text{pert}(\vec{q})] 
    =  J_g \, M^T \, \nabla_{\vec{q}} \, [\cG(\vec{q}) +\cG^\text{pert}(\vec{q})] \, ,
\end{split}
\end{align}
where $\vec{q}= (q, \dot{q}, \ddot{q}, \dddot{q})$ and
\begin{equation}
    M^{-1} = \,\mfrac{\partial (x, y, p_x, p_y)}{\partial (q, \dot{q}, \ddot{q}, \dddot{q})}
     =  
     \begin{pmatrix} 
        \frac{1}{2}\left(1 + \frac{\partial \Phi}{\partial q}\right) & 
        0 & 
        \frac{1}{2}\frac{\partial \Phi}{\partial \ddot{q}} & 
        0 \\ 
        \frac{1}{2}\left(1 - \frac{\partial \Phi}{\partial q}\right) & 
        0 & 
        -\frac{1}{2}\frac{\partial \Phi}{\partial \ddot{q}} &
         0 \\ 
         \frac{\partial p_q}{\partial q} & 
         \frac{1}{2}\left(1 + \frac{\partial \Phi}{\partial q}\right) & 
         \frac{\partial p_q}{\partial \ddot{q}} & 
         \frac{1}{2}\frac{\partial \Phi}{\partial \ddot{q}} \\ 
         \frac{\partial p_q}{\partial q} &
         -\frac{1}{2}\left(1 - \frac{\partial \Phi}{\partial q}\right) &
          \frac{\partial p_q}{\partial \ddot{q}} &
          \frac{1}{2}\frac{\partial \Phi}{\partial \ddot{q}}
        \end{pmatrix}\, . 
\end{equation}
This transformation is well-defined, since, using (\ref{eq: dPHid ddq}),
\begin{equation}
    \det(M^{-1}) = \mfrac{1}{4} (\mfrac{\partial \Phi}{\partial \ddot{q}} )^2
    = 1/\bigl[ 4\, \mfrac{\partial^2 \mathcal{H}_\text{init}^\text{pert}}{\partial \sigma^2}\bigr]^2 
    \, ,
\end{equation}
and we can express
\begin{equation}
    M = \,\mfrac{\partial (q, \dot{q}, \ddot{q}, \dddot{q})}{\partial (x, y, p_x, p_y)} 
    = 
    \begin{pmatrix} 
        1 & 1 & 0 & 0 \\ 
        0 & 0 & 1 & -1 \\
        m_x & m_y & 0 & 0 \\
        \dot{m}_x & \dot{m}_y & m_x & -m_y
    \end{pmatrix} 
\end{equation}
with 
\begin{align}
    &m_x  = \mfrac{\partial \ddot{q}}{\partial x} = \frac{1 - \frac{\partial \Phi}{\partial q}}{\frac{\partial \Phi}{\partial \ddot{q}}}
   \, , \quad 
   m_y = \frac{\partial \ddot{q}}{\partial y} = -\frac{1 + \frac{\partial \Phi}{\partial q}}{\frac{\partial \Phi}{\partial \ddot{q}}}
   \\
    &\dot{m}_x =
    \mfrac{\partial \dddot{q}}{\partial x} =  
    \frac{
        -[\frac{\partial^2 \Phi}{\partial q^2} \dot{q} + \frac{\partial^2 \Phi}{\partial q \partial \ddot{q}} \dddot{q}]
        \frac{\partial\Phi}{\partial\ddot{q}} 
        - (1 - \frac{\partial\Phi}{\partial q})
        [\frac{\partial^2 \Phi}{\partial q \partial \ddot{q}} \dot{q} + \frac{\partial^2 \Phi}{\partial \ddot{q}^2} \dddot{q}]
        }{
          (\frac{\partial\Phi}{\partial\ddot{q}})^2
        }
    \, , 
    \\
    &\dot{m}_y =
    \mfrac{\partial \dddot{q}}{\partial y} =  
    \frac{
        -[\frac{\partial^2 \Phi}{\partial q^2} \dot{q} + \frac{\partial^2 \Phi}{\partial q \partial \ddot{q}} \dddot{q}] 
    \frac{\partial\Phi}{\partial\ddot{q}}  
    + (1 + \frac{\partial\Phi}{\partial q})
    [\frac{\partial^2 \Phi}{\partial q \partial \ddot{q}} \dot{q} + \frac{\partial^2 \Phi}{\partial \ddot{q}^2} \dddot{q}]
    }{
        (\frac{\partial\Phi}{\partial\ddot{q}})^2
        }
\end{align}
Thus we find the higher time-derivative Hamiltonians based on the two-dimensional representation
$\cH_\text{init}(\vec{z})+\cH_\text{init}^\text{pert}(\vec{z})$ and 
$\cG(\vec{z})+\cG^\text{pert}(\vec{z})$ via the coordinate transformation (\ref{eq: coord trafo})
and the higher time-derivative Poisson tensors are 
\begin{equation}
    M J_\text{init} M^T \quad \text{and} \quad M J_g M^T \, .
\end{equation}


\subsection{Illustrative Examples}

We present the specific structure of the higher time-derivative formulation for the example interactions introduced in the previous section, with $\cH_\text{init} = \cH_1$.

Notably, for the specific choice $\cH_\text{init} = \cH_1$
the initial Hamiltonian takes the simple form
\begin{equation}
\label{eq: HTD H1}
    \cH_1 + \cH_\text{init}^\text{pert} = \mfrac{1}{2}\bigl( \dot{q}\, \dot{\Phi} + \omega^2 q\, \Phi \bigr) + \cH_\text{init}^\text{pert}(q, \Phi) \, , 
    \qquad 
    \dot{\Phi} = \mfrac{\partial \Phi}{\partial q}\dot{q} + \mfrac{\partial \Phi}{\partial \ddot{q}}\dddot{q} \, ,
\end{equation}
since $p_x^2 - p_y^2 = \dot{q}\dot{\sigma}$ and $x^2 - y^2 = q\sigma$.
Equivalently, this Hamiltonian is obtained directly from $\mathcal{L}_\text{HD}$ through the Ostrogradsky construction, with canonical variables
\begin{equation}
    Q_1=q\, ,\qquad Q_2=\dot{q}\, ,\qquad
    P_1=\mfrac{1}{2}\dot{\Phi}\, ,\qquad
    P_2=-\mfrac{1}{2}\Phi\, ,
\end{equation}
giving rise to
\begin{equation}
    \cH_\text{Ost}
    =P_1Q_2+P_2\ddot{q}-\mathcal{L}_\text{HD}
    =\mfrac{1}{2}\bigl(\dot{q}\dot{\Phi}+\omega^2q\Phi\bigr)
    +\cH_\text{init}^\text{pert}(q,\Phi)\, .
\end{equation}
Moreover, the corresponding recursion operator $R_g = c_1 \mathbbm{1} + a R_{12} + b_1 R_{13}$ yields $\cG = c_1 \cH_1 + a \cH_2 + b_1 \cH_3$. 
With $p_x^2 + p_y^2 = \frac{1}{2}(\dot{q}^2 + \dot{\sigma}^2)$, $-2 p_x p_y = \frac{1}{2}(\dot{q}^2 - \dot{\sigma}^2)$, 
and analogously for the coordinates, 
the second Hamiltonian thus takes the form
\begin{equation}
\label{eq: HTD G}
    \cG + \cG^\text{pert} = c_1 \cH_1 + \mfrac{1}{4}(a + b_1)\bigl( \dot{q}^2 + \omega^2 q^2 \bigr) + \mfrac{1}{4}(a - b_1)\bigl( \dot{\Phi}^2 + \omega^2 \Phi^2 \bigr) + \cG^\text{pert}(q, \Phi) \, ,
\end{equation}
where $\nabla \cG^\text{pert} = R_g \nabla \cH_\text{init}^\text{pert}$ reads
\begin{equation}
    \mfrac{\partial \cG^\text{pert}}{\partial q} = c_1 \mfrac{\partial \cH_\text{init}^\text{pert}}{\partial q} + (a + b_1) \mfrac{\partial \cH_\text{init}^\text{pert}}{\partial \sigma} \, , \qquad 
    \mfrac{\partial \cG^\text{pert}}{\partial \sigma} = c_1 \mfrac{\partial \cH_\text{init}^\text{pert}}{\partial \sigma} + (a - b_1) \mfrac{\partial \cH_\text{init}^\text{pert}}{\partial q} \, ,
\end{equation}
which is integrable by the constraint (\ref{eq: constraint qsigma}). 

The corresponding higher time-derivative Poisson tensors $M J_1 M^T$ and $M J_g M^T$ are given by the brackets of $q, \dot{q}, \ddot{q}, \dddot{q}$. Under $J_1$, the only non-vanishing brackets are
\begin{equation}
\label{eq: HTD J1}
    \{q, \dddot{q}\}_1 = -\{\dot{q}, \ddot{q}\}_1 = -4\cH_{\sigma\sigma} \, , \quad 
    \{\dot{q}, \dddot{q}\}_1 = 4\mfrac{d}{dt}\cH_{\sigma\sigma} \, , \quad 
    \{\ddot{q}, \dddot{q}\}_1 = 8\cH_{\sigma\sigma}\bigl(\omega^2 + 2\cH_{q\sigma}\bigr) \, .
\end{equation}
Its determinant is proportional to $\cH_{\sigma\sigma}^4$, so that it degenerates precisely at the caustics.
Under $J_g$, for $c_1 = 0$,
\begin{equation}
\begin{alignedat}{2}
\label{eq: HTD Jg}
    &\{q, \dot{q}\}_g = \mfrac{2}{a + b_1} \, , \quad 
    &&\{q, \dddot{q}\}_g = -\{\dot{q}, \ddot{q}\}_g = -\mfrac{2(\omega^2 + 2\cH_{q\sigma})}{a + b_1} \, , \\
    &\{\dot{q}, \dddot{q}\}_g = \mfrac{4}{a + b_1}\mfrac{d}{dt}\cH_{q\sigma} \, , \quad 
    &&\{\ddot{q}, \dddot{q}\}_g = \mfrac{8\cH_{\sigma\sigma}^2}{a - b_1} + \mfrac{2(\omega^2 + 2\cH_{q\sigma})^2}{a + b_1} \, ,
\end{alignedat}
\end{equation}
with $\cH_{\sigma\sigma}$ and $\cH_{q\sigma}$ evaluated at $\sigma = \Phi(q, \ddot{q})$ as before.  
Notably, in the elliptic and hyperbolic regime ($\Omega \neq 0$) the choice $c_1 = 0$ is simply a normalization within the Poisson pencil. 
In the parabolic regime ($\Omega=0$), however, $\tilde{R}_g$ is nilpotent, so that $c_1 \neq 0$ is required and (\ref{eq: HTD Jg}) does not apply. The bi-Hamiltonian structure nevertheless persists: for $a = -b_1$, that is $\lambda = -1$, the second Poisson tensor $M J_g M^T$ has the brackets
\begin{align}
\label{eq: HTD Jg par}
\begin{split}
    &\{q, \dot{q}\}_g = \mfrac{4 b_1}{c_1^2} \, , \quad 
    \{q, \dddot{q}\}_g = -\{\dot{q}, \ddot{q}\}_g = -\mfrac{4}{c_1^2}\bigl[c_1 \cH_{\sigma\sigma} + b_1(\omega^2 + 2\cH_{q\sigma})\bigr] \, , \\
    &\{\dot{q}, \dddot{q}\}_g = \mfrac{4}{c_1^2}\mfrac{d}{dt}\bigl[c_1 \cH_{\sigma\sigma} + 2 b_1 \cH_{q\sigma}\bigr] \, , \quad 
    \{\ddot{q}, \dddot{q}\}_g = \mfrac{4}{c_1^2}(\omega^2 + 2\cH_{q\sigma})\bigl[2 c_1 \cH_{\sigma\sigma} + b_1(\omega^2 + 2\cH_{q\sigma})\bigr] \, ,
\end{split}
\end{align}
which is non-degenerate where $\cH_{\sigma\sigma} \neq 0$.
Together, (\ref{eq: HTD H1})--(\ref{eq: HTD Jg par}) specify the bi-Hamiltonian formulation entirely in terms of $q$ and its time derivatives.

In the following, we give the inversion $\Phi$ and the fourth-order dynamical equation, as well as the bi-Hamiltonian pair following directly from (\ref{eq: HTD H1})--(\ref{eq: HTD Jg par}) for each example. 


\subsubsection{Hyperbolic regime}

In the hyperbolic regime, the general interaction (\ref{eq: gen solutions}) can be written as $\cH_\text{init}^\text{pert} = f_1(u) + f_2(w)$, with $u = y + \lambda x$ and $w = -(x + \lambda y)$, proportional to the second characteristic coordinate $y + x/\lambda$. The equations of motion then decouple into two anharmonic oscillators,
\begin{equation}
\label{eq: uw modes}
    \ddot{u} + \omega^2 u + (\lambda^2 - 1)\, f_1'(u) = 0 \, , \qquad 
    \ddot{w} + \omega^2 w - (\lambda^2 - 1)\, f_2'(w) = 0 \, ,
\end{equation}
where primes denote derivatives with respect to the argument.
With the normalization $a = \lambda^2 + 1$, $b_1 = 2\lambda$ and $c_1 = 0$ of the recursion operator, one obtains $\cG^\text{pert} = (\lambda^2 - 1)[f_1(u) - f_2(w)]$. The bi-Hamiltonian pair (\ref{eq: HTD H1}), (\ref{eq: HTD G}) thus becomes the difference and the sum of the two mode energies,
\begin{align}
\label{eq: sep H}
\begin{split}
    (\lambda^2 - 1)\bigl(\cH_1 + \cH_\text{init}^\text{pert}\bigr) &= \bigl[\mfrac{1}{2}(\dot{u}^2 + \omega^2 u^2) + (\lambda^2 \!-\! 1) f_1(u)\bigr] - \bigl[\mfrac{1}{2}(\dot{w}^2 + \omega^2 w^2) - (\lambda^2 \!-\! 1) f_2(w)\bigr] \, , \\
    \cG + \cG^\text{pert} &= \bigl[\mfrac{1}{2}(\dot{u}^2 + \omega^2 u^2) + (\lambda^2 \!-\! 1) f_1(u)\bigr] + \bigl[\mfrac{1}{2}(\dot{w}^2 + \omega^2 w^2) - (\lambda^2 \!-\! 1) f_2(w)\bigr] \, .
\end{split}
\end{align}
In particular, the second Hamiltonian is bounded from below whenever both mode potentials are, cf.\ \cite{felski2026lie, felski2026three}.

All hyperbolic examples below depend on a single characteristic coordinate, $f_1 = f$ and $f_2 = 0$, so that the interaction acts on $u$ alone while $w$ remains a free oscillator.
The higher time-derivative variable is their difference, $q = (u - w)/(\lambda + 1)$, and the first equation of motion in (\ref{eq: eom qsigma}) reads $\ddot{q} + \omega^2 q = -(\lambda - 1) f'(u)$, which determines $u(q, \ddot{q})$. Hence $\Phi = [2u - (\lambda+1) q]/(\lambda - 1)$ by inverting $f'$.
The master equation (\ref{eq: master}) takes the compact form
\begin{equation}
\label{eq: hyp master}
    (\mfrac{d^2}{dt^2} + \omega^2)\, u = (\lambda + 1)(\ddot{q} + \omega^2 q) \, .
\end{equation}
The bi-Hamiltonian pair (\ref{eq: sep H}) is expressed in terms of the higher time-derivative variable by $u = \frac{1}{2}[(\lambda + 1) q + (\lambda - 1)\Phi]$, read off from the inversion of $f'$, and $w = u - (\lambda + 1) q$. The Poisson tensors (\ref{eq: HTD J1}), (\ref{eq: HTD Jg}) depend on the interaction only through $f''(u)$, with $\cH_{\sigma\sigma} = \frac{1}{4}(\lambda - 1)^2 f''(u)$, $\cH_{q\sigma} = \frac{1}{4}(\lambda^2 - 1) f''(u)$, $a + b_1 = (\lambda + 1)^2$ and $a - b_1 = (\lambda - 1)^2$.
\medskip

\emph{Polynomial interactions. }
Beginning with the general wave polynomial interactions in the hyperbolic case (\ref{eq: gen wave poly}), we consider the examples of third and fourth order interactions. 

At third order: 
\begin{equation}
    \cH_\text{init}^\text{pert}(x, y) = g (y + \lambda x)^3 
    \quad \to \quad
    \cH_\text{init}^\text{pert}(q, \sigma) = g \bigl(\mfrac{\lambda+1}{2} q + \mfrac{\lambda-1}{2} \sigma\bigr)^3 \, .
\end{equation}
Thus the first equation of motion (\ref{eq: eom qsigma}) takes the form 
\begin{equation}
\label{eq: cubic first eom}
    \ddot{q} + \omega^2 q = -2 \mfrac{\partial \cH_\text{init}^\text{pert}}{\partial \sigma} 
    = -3 g (\lambda-1) \bigl(\mfrac{\lambda+1}{2} q + \mfrac{\lambda-1}{2} \sigma\bigr)^2
\end{equation}
which can be solved for 
\begin{equation}
    \sigma = \Phi(q,\ddot{q}) 
    = -\bigl(\mfrac{\lambda + 1}{\lambda - 1}\bigr)\, q 
    \pm \mfrac{2}{\lambda - 1} \sqrt{-\mfrac{\ddot{q} + \omega^2 q}{3 g \,(\lambda - 1)}} \, \in \mathbb{R} \, , \qquad \lambda \neq \pm 1\, .
\end{equation}
The radicand is non-negative along every trajectory, since by (\ref{eq: cubic first eom}) it equals $(\frac{\lambda+1}{2} q + \frac{\lambda-1}{2} \sigma)^2$; the two signs correspond to the sign of this term, and the branches are joined at the caustic $\cH_{\sigma\sigma} \propto \frac{\lambda+1}{2} q + \frac{\lambda-1}{2} \sigma = 0$.
The higher time-derivative equation of motion thus becomes
\begin{equation}
    [q^{(4)} 
    + 2\omega^2 \ddot{q} + \omega^4 q ]
    + \omega^2 (\ddot{q} + \omega^2 q) 
    - \mfrac{(\dddot{q} + \omega^2 \dot{q})^2}{2(\ddot{q} + \omega^2 q)}
    \mp 2(\lambda + 1) \sqrt{3g (\lambda - 1)} \, \bigl[-(\ddot{q} + \omega^2 q)\bigr]^{3/2}
    =   0 \, .
\end{equation}
With
\begin{equation}
\label{eq: u hyperbolic cubic}
    u = \pm\sqrt{-(\ddot{q} + \omega^2 q)/(3g(\lambda-1))} \, ,
\end{equation}
this is simply the compact form (\ref{eq: hyp master}), normalized by the factor $-(\lambda - 1) f''(u) = -6g(\lambda - 1)u$. 
In addition to the degenerate Pais--Uhlenbeck operator in the first bracket, the linear term $\omega^2(\ddot{q} + \omega^2 q)$ and the kinematic term $\propto (\dddot{q} + \omega^2 \dot{q})^2$ originate in the nonlinear dependence of $u$ on $\ddot{q} + \omega^2 q$, while only the last term carries the coupling $g$, with its sign distinguishing the two branches $u \gtrless 0$. In particular, the limit $g \to 0$ does not recover the degenerate Pais--Uhlenbeck equation, as the inversion $\Phi$ diverges.
The corresponding bi-Hamiltonian pair follows from (\ref{eq: sep H}) with $u$ in (\ref{eq: u hyperbolic cubic}),
and the Poisson tensors from (\ref{eq: HTD J1}), (\ref{eq: HTD Jg}) with $f''(u) = 6 g u$.

Similarly, quartic interactions yield
\begin{equation}
    \cH_\text{init}^\text{pert}(x, y) = g (y + \lambda x)^4 
    \quad \to \quad
    \cH_\text{init}^\text{pert}(q, \sigma) = g \bigl(\mfrac{\lambda+1}{2} q + \mfrac{\lambda-1}{2} \sigma\bigr)^4 \, ,
\end{equation}
the first equation of motion (\ref{eq: eom qsigma}) becomes
\begin{equation}
    \ddot{q} + \omega^2 q = -2 \mfrac{\partial \cH_\text{init}^\text{pert}}{\partial \sigma} 
    = -4 g (\lambda-1) \bigl(\mfrac{\lambda+1}{2} q + \mfrac{\lambda-1}{2} \sigma\bigr)^3
\end{equation}
so that
\begin{equation}
    \sigma = \Phi(q,\ddot{q}) 
    = -\bigl(\mfrac{\lambda + 1}{\lambda - 1}\bigr)\, q +
    \mfrac{2}{\lambda - 1} \mfrac{[-(\ddot{q} + \omega^2 q)]^{1/3}}{[4g (\lambda - 1)]^{1/3}}
    \, , \qquad \lambda \neq \pm 1\, .
\end{equation}
The higher time-derivative equation of motion becomes
\begin{equation}
    [q^{(4)} 
    + 2\omega^2 \ddot{q} + \omega^4 q ]
    + 2\omega^2 (\ddot{q} + \omega^2 q) 
    - \mfrac{2(\dddot{q} + \omega^2 \dot{q})^2}{3(\ddot{q} + \omega^2 q)}
    - 3(\lambda + 1) \bigl(4g (\lambda - 1)\bigr)^{1/3} \bigl[-(\ddot{q} + \omega^2 q)\bigr]^{5/3}
    = 0\, ,
\end{equation}
which is again the compact form (\ref{eq: hyp master}), now normalized by $-(\lambda - 1) f''(u) = -12g(\lambda - 1)u^2$ with the real cube root $u = [-(\ddot{q} + \omega^2 q)/(4g(\lambda - 1))]^{1/3}$. Unlike in the cubic case, the inversion is unique, since the remaining two roots are complex. Correspondingly, the caustic $\cH_{\sigma\sigma} = 3g(\lambda - 1)^2 u^2 = 0$, that is $\ddot{q} + \omega^2 q = 0$, does not join different branches; there $\Phi$ remains continuous, while $\partial\Phi/\partial\ddot{q}$ diverges. The bi-Hamiltonian formulation follows analogously with $f''(u) = 12 g u^2$.
\medskip

\emph{Non-polynomial interactions of exponential-type:}
For the exponential-type interaction (\ref{eq: toda IA}), one finds
\begin{equation}
    \ddot{q} + \omega^2 q 
    = -2 \mfrac{\partial \cH_\text{init}^\text{pert}}{\partial \sigma}
    = -\kappa g (\lambda-1) \, 
    \mathrm{exp}[\kappa (\mfrac{\lambda+1}{2}\,  q + \mfrac{\lambda-1}{2} \, \sigma)]
\end{equation}
resulting in 
\begin{equation}
    \Phi(q, \ddot{q}) 
    = -\bigl(\mfrac{\lambda + 1}{\lambda - 1}\bigr)\, q 
    + \mfrac{2}{\kappa(\lambda - 1)} \ln\bigl( \mfrac{-(\ddot{q} + \omega^2 q)}{\kappa g (\lambda - 1)} \bigr)
\end{equation}
and the fourth-order dynamical equation
\begin{equation}
   [q^{(4)} 
   +\omega^2 \ddot{q}] 
   - \mfrac{(\dddot{q} + \omega^2 \dot{q})^2}{\ddot{q} + \omega^2 q}
   + \omega^2 (\ddot{q} + \omega^2 q) \ln\bigl( \mfrac{-(\ddot{q} + \omega^2 q)}{\kappa g (\lambda - 1)} \bigr)
   - \kappa (\lambda + 1) \bigl(\ddot{q} + \omega^2 q\bigr)^2
   = 0
\end{equation}
which is the compact form (\ref{eq: hyp master}), now normalized by 
$
    -(\lambda - 1) f''(u) = \kappa(\ddot{q} + \omega^2 q)
$ with 
\begin{equation}
\label{eq: u exp}
    u = \mfrac{1}{\kappa}\ln\bigl(\mfrac{-(\ddot{q} + \omega^2 q)}{\kappa g (\lambda - 1)}\bigr) \, .
\end{equation} 
Substituting (\ref{eq: u exp}) and $w = u - (\lambda + 1) q$ into (\ref{eq: sep H}), the Hamiltonians become
\begin{align}
\label{eq: exp H}
\begin{split}
    \cH_1 + \cH_\text{init}^\text{pert} &= \mfrac{1}{\kappa(\lambda - 1)}\Bigl[ \mfrac{\dot{q}(\dddot{q} + \omega^2 \dot{q})}{\ddot{q} + \omega^2 q} + \omega^2 q\, \ln\bigl(\mfrac{-(\ddot{q} + \omega^2 q)}{\kappa g (\lambda - 1)}\bigr) - (\ddot{q} + \omega^2 q) \Bigr] - \mfrac{\lambda + 1}{2(\lambda - 1)}\bigl(\dot{q}^2 + \omega^2 q^2\bigr) \, , \\
    \cG + \cG^\text{pert} &= \mfrac{(\dddot{q} + \omega^2 \dot{q})^2}{\kappa^2 (\ddot{q} + \omega^2 q)^2} + \mfrac{\omega^2}{\kappa^2} \ln^2\bigl(\mfrac{-(\ddot{q} + \omega^2 q)}{\kappa g (\lambda - 1)}\bigr) 
    + \mfrac{1}{2}(\lambda + 1)^2\bigl(\dot{q}^2 + \omega^2 q^2\bigr) 
     \\
    &\quad - \mfrac{\lambda + 1}{\kappa}\Bigl[ (\ddot{q} + \omega^2 q) + \mfrac{\dot{q}(\dddot{q} + \omega^2 \dot{q})}{\ddot{q} + \omega^2 q} + \omega^2 q\, \ln\bigl(\mfrac{-(\ddot{q} + \omega^2 q)}{\kappa g (\lambda - 1)}\bigr) \Bigr] \, ,
\end{split}
\end{align}
and since $f''(u) = -\kappa(\ddot{q} + \omega^2 q)/(\lambda - 1)$ at $u$ given by (\ref{eq: u exp}), the Poisson tensors (\ref{eq: HTD J1}), (\ref{eq: HTD Jg}) are polynomial in $q$ and its derivatives,
\begin{align}
\label{eq: exp J1}
\begin{split}
    &\{q, \dddot{q}\}_1 = -\{\dot{q}, \ddot{q}\}_1 = \kappa(\lambda - 1)(\ddot{q} + \omega^2 q) \, , \quad 
    \{\dot{q}, \dddot{q}\}_1 = -\kappa(\lambda - 1)(\dddot{q} + \omega^2 \dot{q}) \, , \\
    &\{\ddot{q}, \dddot{q}\}_1 = -2\kappa(\lambda - 1)(\ddot{q} + \omega^2 q)\bigl[\omega^2 - \mfrac{1}{2}\kappa(\lambda + 1)(\ddot{q} + \omega^2 q)\bigr] \, ,
\end{split}
\end{align}
and
\begin{equation}
\label{eq: exp Jg}
\begin{alignedat}{2}
    &\{q, \dot{q}\}_g = \mfrac{2}{(\lambda + 1)^2} \, , \quad 
    &&\{q, \dddot{q}\}_g = -\{\dot{q}, \ddot{q}\}_g = -\mfrac{2\omega^2 - \kappa(\lambda + 1)(\ddot{q} + \omega^2 q)}{(\lambda + 1)^2} \, , \\
    &\{\dot{q}, \dddot{q}\}_g = -\mfrac{\kappa(\dddot{q} + \omega^2 \dot{q})}{\lambda + 1} \, , \quad
    &&\{\ddot{q}, \dddot{q}\}_g = \mfrac{1}{2}\kappa^2 (\ddot{q} + \omega^2 q)^2 + \mfrac{[2\omega^2 - \kappa(\lambda + 1)(\ddot{q} + \omega^2 q)]^2}{2(\lambda + 1)^2} \, .
\end{alignedat}
\end{equation}


\subsubsection{Parabolic regime}

For $\cH_\text{init} = \cH_1$, the parabolic regime satisfies $\lambda = \pm 1$. While for $\lambda = 1$ the first equation of motion decouples as described above, for $\lambda = -1$ the deformations depend on $y - x = -\sigma$, with the general interaction $\cH_\text{init}^\text{pert} = f_1(\sigma) + q\, f_2(\sigma)$. The equations of motion (\ref{eq: eom qsigma}),
\begin{equation}
\label{eq: par eom qsigma}
    \ddot{\sigma} + \omega^2 \sigma = -2 f_2(\sigma) \, , \qquad 
    \ddot{q} + \omega^2 q = -2 \bigl[ f_1'(\sigma) + q\, f_2'(\sigma) \bigr] \, ,
\end{equation}
show that $\sigma$ is an autonomous anharmonic oscillator which drives $q$.
Since $\Omega = 0$, the recursion operator requires $c_1 \neq 0$. With $c_1 = 1$ and $a = -b_1$, one finds $\cG^\text{pert} = \cH_\text{init}^\text{pert} - 2 b_1 F_2(\sigma)$ with $F_2' = f_2$, and the second Hamiltonian (\ref{eq: HTD G}) becomes
\begin{equation}
\label{eq: par G}
    \cG + \cG^\text{pert} = \cH_1 + \cH_\text{init}^\text{pert} - b_1 \bigl[ \mfrac{1}{2} \bigl( \dot{\Phi}^2 + \omega^2 \Phi^2 \bigr) + 2 F_2(\Phi) \bigr] \, .
\end{equation}
The dynamical flow $\vec{v}$ is thus generated by both the first Hamiltonian and by the energy of the mode $\sigma = \Phi$, while the Poisson tensors are (\ref{eq: HTD J1}) and (\ref{eq: HTD Jg par}) with $c_1 = 1$.

As in the hyperbolic case, the following examples depend on a single variable, $f_1 = f$ and $f_2 = 0$ for simplicity. Thus $\sigma$ is a free oscillator, the master equation (\ref{eq: master}) reduces to $(\frac{d^2}{dt^2} + \omega^2)\Phi = 0$ with $f'(\Phi) = -\frac{1}{2}(\ddot{q} + \omega^2 q)$, and the Poisson tensors depend on the interaction only through $\cH_{\sigma\sigma} = f''(\Phi)$, with $\cH_{q\sigma} = 0$.
\medskip

\emph{Polynomial interactions. }
For the polynomial interactions $\cH_\text{init}^\text{pert} = \frac{g}{k} (x-y)^k$ with $k \geq 2$, the first equation of motion
\begin{equation}
    \ddot{q} + \omega^2 q = -2 \mfrac{\partial \cH_\text{init}^\text{pert}}{\partial \sigma} = -2 g\, \sigma^{k-1}
\end{equation}
is solved by
\begin{equation}
\label{eq: par poly Phi}
    \Phi(q, \ddot{q}) = \pm \bigl[ -\mfrac{\ddot{q} + \omega^2 q}{2g} \bigr]^{\frac{1}{k-1}} \, ,
\end{equation}
with both branches for odd $k$ joined at the caustic $\ddot{q} + \omega^2 q = 0$, and a unique real root (upper sign) for even $k$. 
The fourth-order dynamical equation
\begin{equation}
\label{eq: par poly eom}
    q^{(4)} + \omega^2 \ddot{q} - \mfrac{k-2}{k-1}\, \mfrac{(\dddot{q} + \omega^2 \dot{q})^2}{\ddot{q} + \omega^2 q} + (k-1)\, \omega^2 (\ddot{q} + \omega^2 q) = 0
\end{equation}
is independent of the branch and of the coupling $g$, since the master equation is linear and homogeneous in $\Phi \propto g^{-1/(k-1)}$. 
The coupling enters only in the bi-Hamiltonian pair,
\begin{align}
\label{eq: par poly H}
\begin{split}
    \cH_1 + \cH_\text{init}^\text{pert} &= \pm \mfrac{1}{2} \bigl[ -\mfrac{\ddot{q} + \omega^2 q}{2g} \bigr]^{\frac{1}{k-1}} \Bigl[ \mfrac{\dot{q} (\dddot{q} + \omega^2 \dot{q})}{(k-1) (\ddot{q} + \omega^2 q)} + \mfrac{(k-1)\, \omega^2 q - \ddot{q}}{k} \Bigr] \, , \\
    \cG + \cG^\text{pert} &= \cH_1 + \cH_\text{init}^\text{pert} - \mfrac{b_1}{2} \bigl[ -\mfrac{\ddot{q} + \omega^2 q}{2g} \bigr]^{\frac{2}{k-1}} \Bigl[ \mfrac{(\dddot{q} + \omega^2 \dot{q})^2}{(k-1)^2 (\ddot{q} + \omega^2 q)^2} + \omega^2 \Bigr] \, ,
\end{split}
\end{align}
and in the Poisson tensors
\begin{align}
\label{eq: par poly J}
\begin{split}
    &\{q, \dddot{q}\}_1 = -\{\dot{q}, \ddot{q}\}_1 = \mp 4 (k-1)\, g\, \bigl[ -\mfrac{\ddot{q} + \omega^2 q}{2g} \bigr]^{\frac{k-2}{k-1}} \, , \quad \\
    &\{\dot{q}, \dddot{q}\}_1 = \pm 4 (k-2)\, g\, \bigl[ -\mfrac{\ddot{q} + \omega^2 q}{2g} \bigr]^{\frac{k-2}{k-1}} \mfrac{(\dddot{q} + \omega^2 \dot{q})}{(\ddot{q} + \omega^2 q)} \, , \\
    &\{\ddot{q}, \dddot{q}\}_1 = \pm 8 (k-1)\, g\, \omega^2 \bigl[ -\mfrac{\ddot{q} + \omega^2 q}{2g} \bigr]^{\frac{k-2}{k-1}} \, , \\
    &\{q, \dot{q}\}_g = 4 b_1 \, , \quad \\
    &\{q, \dddot{q}\}_g = -\{\dot{q}, \ddot{q}\}_g = \mp 4 (k-1)\, g\, \bigl[ -\mfrac{\ddot{q} + \omega^2 q}{2g} \bigr]^{\frac{k-2}{k-1}} - 4 b_1 \omega^2 \, , \\
    &\{\dot{q}, \dddot{q}\}_g = \pm 4 (k-2)\, g\, \bigl[ -\mfrac{\ddot{q} + \omega^2 q}{2g} \bigr]^{\frac{k-2}{k-1}} \mfrac{(\dddot{q} + \omega^2 \dot{q})}{(\ddot{q} + \omega^2 q)} \, , \quad \\
    &\{\ddot{q}, \dddot{q}\}_g = \pm 8 (k-1)\, g\, \omega^2 \bigl[ -\mfrac{\ddot{q} + \omega^2 q}{2g} \bigr]^{\frac{k-2}{k-1}} + 4 b_1 \omega^4 \, .
\end{split}
\end{align}

For $k = 2$, the inversion is linear and the fourth-order equation (\ref{eq: par poly eom}) is precisely the degenerate Pais--Uhlenbeck equation $(\frac{d^2}{dt^2} + \omega^2)^2 q = 0$ with the well-established secular solutions, which thus arises as the simplest member of the parabolic deformations. 
With $b_1 = -g/\omega^2$, that is $R_g = \mathbbm{1} + \frac{g}{\omega^2}(R_{12} - R_{13})$, chosen such that $M J_g M^T$ decouples $(q, \dot{q})$ from $(\ddot{q}, \dddot{q})$, the bi-Hamiltonian formulation then reduces to
\begin{align}
\label{eq: PU H}
\begin{split}
    \cH_1 + \cH_\text{init}^\text{pert} &= \mfrac{1}{8g}(\ddot{q} + \omega^2 q)^2 - \mfrac{1}{4g}\bigl[\dot{q}(\dddot{q} + \omega^2 \dot{q}) + \omega^2 q (\ddot{q} + \omega^2 q)\bigr] \, , \\
    \cG + \cG^\text{pert} &= \cH_1 + \cH_\text{init}^\text{pert} + \mfrac{1}{8g\omega^2}\bigl[(\dddot{q} + \omega^2 \dot{q})^2 + \omega^2 (\ddot{q} + \omega^2 q)^2\bigr] \, ,
\end{split}
\end{align}
with the constant Poisson tensors
\begin{equation}
\label{eq: PU J}
    M J_1 M^T = 4g \scalebox{0.8}{$\begin{pmatrix}
        0 & 0 & 0 & -1 \\
        0 & 0 & 1 & 0 \\
        0 & -1 & 0 & 2\omega^2 \\
        1 & 0 & -2\omega^2 & 0
    \end{pmatrix}$} \, , \qquad 
    M J_g M^T = 4g \scalebox{0.8}{$\begin{pmatrix}
        0 & -\omega^{-2} & 0 & 0 \\
        \omega^{-2} & 0 & 0 & 0 \\
        0 & 0 & 0 & \omega^2 \\
        0 & 0 & -\omega^2 & 0
    \end{pmatrix}$} \, .
\end{equation}

For $k > 2$, the free oscillation $\sigma= \Phi = A \cos(\omega t + \varphi_0)$ drives $q$ as $\ddot{q} + \omega^2 q = -2 g \, \Phi^{k-1}$. For even $k$, this driving contains the fundamental frequency $\omega$, so that the resonance and its secular growth persist. But for odd $k$ it contains only even harmonics, so that $q$ remains bounded and the resonance is semisimple rather than of Jordan type, despite the nilpotent recursion operator.
\medskip

\emph{Non-polynomial interactions of exponential-type:}
For the parabolic counterpart of the exponential-type interaction (\ref{eq: toda IA}), $\cH_\text{init}^\text{pert} = g\, e^{\kappa (x-y)}$, the first equation of motion
\begin{equation}
    \ddot{q} + \omega^2 q = -2 \mfrac{\partial \cH_\text{init}^\text{pert}}{\partial \sigma} = -2 g \kappa\, e^{\kappa \sigma}
\end{equation}
results in the single-valued inversion
\begin{equation}
    \Phi(q, \ddot{q}) = \mfrac{1}{\kappa} \ln\bigl( -\mfrac{\ddot{q} + \omega^2 q}{2 g \kappa} \bigr)
\end{equation}
and the fourth-order dynamical equation
\begin{equation}
\label{eq: par exp eom}
    q^{(4)} + \omega^2 \ddot{q} - \mfrac{(\dddot{q} + \omega^2 \dot{q})^2}{\ddot{q} + \omega^2 q} + \omega^2 (\ddot{q} + \omega^2 q) \ln\bigl( -\mfrac{\ddot{q} + \omega^2 q}{2 g \kappa} \bigr) = 0 \, .
\end{equation}
The bi-Hamiltonian pair becomes
\begin{align}
\label{eq: par exp H}
\begin{split}
    \cH_1 + \cH_\text{init}^\text{pert} &= \mfrac{\dot{q} (\dddot{q} + \omega^2 \dot{q})}{2 \kappa (\ddot{q} + \omega^2 q)} + \mfrac{\omega^2 q}{2 \kappa} \ln\bigl( -\mfrac{\ddot{q} + \omega^2 q}{2 g \kappa} \bigr) - \mfrac{\ddot{q} + \omega^2 q}{2 \kappa} \, , \\
    \cG + \cG^\text{pert} &= \cH_1 + \cH_\text{init}^\text{pert} - \mfrac{b_1}{2 \kappa^2} \Bigl[ \mfrac{(\dddot{q} + \omega^2 \dot{q})^2}{(\ddot{q} + \omega^2 q)^2} + \omega^2 \ln^2\bigl( -\mfrac{\ddot{q} + \omega^2 q}{2 g \kappa} \bigr) \Bigr] \, ,
\end{split}
\end{align}
with the Poisson tensors
\begin{align}
\label{eq: par exp J}
\begin{split}
    &\{q, \dddot{q}\}_1 = -\{\dot{q}, \ddot{q}\}_1 = 2 \kappa (\ddot{q} \!+\! \omega^2 q) \, , \,\,\, 
    \{\dot{q}, \dddot{q}\}_1 = -2 \kappa (\dddot{q} \!+\! \omega^2 \dot{q}) \, , \,\,\,
    \{\ddot{q}, \dddot{q}\}_1 = -4 \kappa \omega^2 (\ddot{q} \!+\! \omega^2 q) \, , \\
    &\{q, \dot{q}\}_g = 4 b_1 \, , \quad 
    \{q, \dddot{q}\}_g = -\{\dot{q}, \ddot{q}\}_g = 2 \kappa (\ddot{q} + \omega^2 q) - 4 b_1 \omega^2 \, , \\
    &\{\dot{q}, \dddot{q}\}_g = -2 \kappa (\dddot{q} + \omega^2 \dot{q}) \, , \quad 
    \{\ddot{q}, \dddot{q}\}_g = -4 \kappa \omega^2 (\ddot{q} + \omega^2 q) + 4 b_1 \omega^4 \, ,
\end{split}
\end{align}
which are linear in $q$ and its derivatives, since $\cH_{\sigma\sigma} = -\frac{\kappa}{2}(\ddot{q} + \omega^2 q)$.


\subsubsection{Elliptic regime}

For the general elliptic interactions $\cH_\text{init}^\text{pert} = \text{Re}\, F(y + \lambda x)$ with $\lambda = \mathrm{e}^{i\varphi}$, the two characteristic modes are complex conjugate, and the equations of motion combine into the single complex equation
\begin{equation}
\label{eq: complex mode}
    \ddot{u} + \omega^2 u = \mfrac{1}{2}(1 - \lambda^2)\, F'(u) \, , \qquad u = y + \lambda x \, ,
\end{equation}
with $q = \text{Re}(\mathrm{e}^{-i\varphi/2} u)/\cos(\frac{\varphi}{2})$. 
With the normalization $a = 2\cos\varphi$, $b_1 = 2$ and $c_1 = 0$, the bi-Hamiltonian pair is given by the conserved complex energy of this mode,
\begin{equation}
\label{eq: complex H}
    \sin\varphi\, \bigl(\cH_1 + \cH_\text{init}^\text{pert}\bigr) = \text{Im}\, \mathcal{E} \, , \quad 
    \cG + \cG^\text{pert} = 2\, \text{Re}\, \mathcal{E} \, , \quad 
    \mathcal{E} = \mathrm{e}^{-i\varphi}\bigl[ \mfrac{1}{2}\dot{u}^2 + \mfrac{1}{2}\omega^2 u^2 - \mfrac{1}{2}(1 - \lambda^2) F(u) \bigr] \, .
\end{equation}
Its real and imaginary parts play the role of the sum and the difference of the oscillator energies.

\emph{Polynomial interactions.}
For the harmonic polynomial interactions in the elliptic case (\ref{eq: gen harm poly}), for which $\lambda_1\lambda_2 = 1$ implies $\xi^2 + \chi^2 = 1$, the example of third-order interactions is given by the integrable curl-force Hamiltonian of Appendix~A of \cite{felski2026curl}, with $\xi + i\chi = \mathrm{e}^{2\pi i/3}$,
\begin{equation}
    \cH_\text{init}^\text{pert}(x, y) = g (x^2 y - x y^2) 
    \quad \to \quad
    \cH_\text{init}^\text{pert}(q, \sigma) = \mfrac{g}{4} (q^2 \sigma - \sigma^3) \, .
\end{equation}
The first equation of motion (\ref{eq: eom qsigma}) becomes $\ddot{q} + \omega^2 q = -\frac{g}{2}(q^2 - 3\sigma^2)$, so that
\begin{equation}
    \sigma = \Phi(q,\ddot{q}) = \pm \sqrt{\mfrac{1}{3}\bigl( q^2 + \mfrac{2}{g}(\ddot{q} + \omega^2 q) \bigr)} \, ,
\end{equation}
and the second equation of motion yields the master equation $(\frac{d^2}{dt^2} + \omega^2 + g q)\, \Phi = 0$. 
Normalized by $-2\cH_{\sigma\sigma} = 3 g \Phi$, this results in the fourth-order dynamical equation
\begin{equation}
\label{eq: CF eom}
    q^{(4)} + \omega^2 \ddot{q} + g\bigl(\dot{q}^2 + q \ddot{q}\bigr) 
    - \mfrac{(\dddot{q} + \omega^2 \dot{q} + g q \dot{q})^2}{g q^2 + 2(\ddot{q} + \omega^2 q)} 
    + (\omega^2 + g q)\bigl[ g q^2 + 2(\ddot{q} + \omega^2 q) \bigr] = 0 \, ,
\end{equation}
which, notably, holds identically on both branches of $\Phi$.
The bi-Hamiltonian pair (\ref{eq: HTD H1}), (\ref{eq: HTD G}) for the recursion operator $R_g \propto R_{12} - 2R_{13}$ of \cite{felski2026curl}, that is at $a = -1$, $b_1 = 2$ and $c_1 = 0$, becomes
\begin{align}
\label{eq: CF H}
\begin{split}
    \cH_1 + \cH_\text{init}^\text{pert} &= \mfrac{1}{6\Phi}\Bigl[ \bigl(q^2 + \mfrac{2}{g}(\ddot{q} + \omega^2 q)\bigr)\bigl(\omega^2 q + \mfrac{g}{3} q^2 - \mfrac{1}{3}(\ddot{q} + \omega^2 q)\bigr) + q \dot{q}^2 + \mfrac{1}{g}\dot{q}(\dddot{q} + \omega^2 \dot{q}) \Bigr] \, , \\
    \cG + \cG^\text{pert} &= \mfrac{1}{4}\dot{q}^2 - \mfrac{\bigl(q \dot{q} + \frac{1}{g}(\dddot{q} + \omega^2 \dot{q})\bigr)^2}{4\bigl(q^2 + \frac{2}{g}(\ddot{q} + \omega^2 q)\bigr)} - \mfrac{\omega^2}{2g}(\ddot{q} + \omega^2 q) - \mfrac{g}{6} q^3 - \mfrac{1}{2} q (\ddot{q} + \omega^2 q) \, ,
\end{split}
\end{align}
and the Poisson tensors (\ref{eq: HTD J1}), (\ref{eq: HTD Jg}) are
\begin{align}
\label{eq: CF J}
\begin{split}
    &\{q, \dddot{q}\}_1 = -\{\dot{q}, \ddot{q}\}_1 = 6 g \Phi \, , \quad 
    \{\dot{q}, \dddot{q}\}_1 = -6 g \dot{\Phi} \, , \quad 
    \{\ddot{q}, \dddot{q}\}_1 = -12 g \Phi (\omega^2 + g q) \, , \\
    &\{q, \dot{q}\}_g = 2 \, , \,\,\, 
    \{q, \dddot{q}\}_g = -\{\dot{q}, \ddot{q}\}_g = -2(\omega^2 \!+\! g q) \, , \,\,\, 
    \{\dot{q}, \dddot{q}\}_g = 2 g \dot{q} \, , \,\,\,
    \{\ddot{q}, \dddot{q}\}_g = 2\omega^4 - 4 g \ddot{q} \, .
\end{split}
\end{align}
While the first formulation distinguishes the two branches through the sign of $\Phi$, the second is single-valued, with a rational Hamiltonian and a Poisson tensor that is polynomial in $q$ and its derivatives.

With $g = -\mu$, this is the curl-force system of \cite{felski2026curl} at $\alpha = -\beta = \omega^2$ and $\nu = 0$, whose second Hamiltonian coincides with $-(\cG + \cG^\text{pert})$. The quartic contribution $\nu$ of \cite{felski2026curl} belongs to the same class of harmonic polynomials (\ref{eq: gen harm poly}) and is treated analogously. The higher time-derivative formulation (\ref{eq: CF eom})--(\ref{eq: CF J}) thus provides a single-variable fourth-order description of the bi-Hamiltonian system of \cite{felski2026curl}.
Notably, this is a genuine higher time-derivative formulation, in contrast to the potentialization discussed in \cite{felski2026curl} where a complex variable is introduced by identifying $\ddot{q} + \omega^2 q$ with a characteristic mode, so that it is determined only up to free harmonic solutions and does not yield an invertible map between the phase spaces. Here, $q = x + y$ is a real coordinate of the system itself, the map (\ref{eq: coord trafo}) to $(q, \dot{q}, \ddot{q}, \dddot{q})$ is invertible away from the caustics, and the bi-Hamiltonian structure carries over explicitly to the fourth-order formulation.

\emph{Non-polynomial interactions.}
For non-polynomial elliptic interactions, both complex conjugate characteristic modes enter the first equation of motion, so that its inversion for $\sigma$ is in general not explicit.
In the case of the harmonic exponential-type interaction (\ref{eq: harm exp IA}) with $\xi + i\chi = \lambda = \mathrm{e}^{i\varphi}$, for example, where $\cH_\text{init}^\text{pert} = \text{Re}[(g_1 - i g_2)\, \mathrm{e}^{\kappa u}]$ with $u = y + \lambda x = \frac{1}{2}[(\lambda + 1) q + (\lambda - 1)\sigma]$,
one finds
\begin{align}
\begin{split}
    \ddot{q} + \omega^2 q 
    &= -2 \mfrac{\partial \cH_\text{init}^\text{pert}}{\partial \sigma}
    = 2\kappa \sin\tfrac{\varphi}{2}\, e^{\kappa (y + \xi x)} \bigl[ g_1 \sin(\kappa \chi x + \tfrac{\varphi}{2}) - g_2 \cos(\kappa \chi x + \tfrac{\varphi}{2}) \bigr] \, ,
\end{split}
\end{align}
with $x = \frac{1}{2}(q + \sigma)$ and $y = \frac{1}{2}(q - \sigma)$.
This transcendental equation for $\sigma$ can not be inverted in closed form. Nevertheless, $\Phi(q, \ddot{q})$, and with it the fourth-order equation and the bi-Hamiltonian formulation (\ref{eq: HTD H1})--(\ref{eq: HTD Jg}), can be given implicitly in terms of its roots. 
\medskip

The correspondence between the algebraic classification of the recursion operators, the structure of the admissible interactions, the nature of the conserved quantities and the resulting dynamical properties is summarized in Table~\ref{tab:classification}.

 \begin{table}[t]
      \centering
      \footnotesize
      \renewcommand{\arraystretch}{1.15}
      \setlength{\tabcolsep}{4pt}
      
            \begin{tabularx}{\textwidth}{
                  >{\raggedright\arraybackslash}p{0.25\textwidth}
                  *{3}{>{\raggedright\arraybackslash}X}}
            \toprule
            \textbf{Characteristic}
            & \textbf{Hyperbolic}
            & \textbf{Parabolic}
            & \textbf{Elliptic}
            \\
            \specialrule{\lightrulewidth}{\aboverulesep}{1.5pt}\specialrule{\lightrulewidth}{0pt}{\belowrulesep}
            
            Discriminant {\scriptsize (\ref{eq: discriminant})}
            & $\Omega>0$
            & $\Omega=0$
            & $\Omega<0$
            \\ \addlinespace[2pt]
            
            Traceless recursion operator {\scriptsize (\ref{eq: Rtilde square}), (\ref{eq: discriminant})}
            & $\widetilde R_g^2=\Omega\mathbbm{1}$
            & $\widetilde R_g^2=0$
            & $\widetilde R_g^2=-|\Omega|\mathbbm{1}$
            \\   \addlinespace[2pt]
            
            Recursion modes
            & $\cosh(k\eta),\sinh(k\eta)$ {\scriptsize (\ref{eq: rec hyperbolic}), (\ref{eq: rec alternating})}
            & $1,k$ (Jordan) {\scriptsize (\ref{eq: rec jordan})}
            & $\cos(k\theta),\sin(k\theta)$ {\scriptsize (\ref{eq: rec polar})}
            \\  
            
            \midrule
            
            Interaction PDE {\scriptsize (\ref{eq: Hpert diffconstraint}), (\ref{eq: PDE factor})--(\ref{eq: discriminant})}
            & Wave type
            & Repeated characteristic
            & Laplace type
            \\ \addlinespace[2pt]
            
            General interactions {\scriptsize (\ref{eq: gen solutions})}
            & $f_1(u_1)+f_2(u_2)$
            & $f_1(u)+xf_2(u)$
            & $\operatorname{Re}F(u)$
            \\ \addlinespace[2pt]
            
            Polynomial interactions
            & Wave polynomials {\scriptsize (\ref{eq: gen wave poly})}
            & Jordan-type polynomials {\scriptsize (\ref{eq: jordan poly})}
            & Harmonic polynomials {\scriptsize (\ref{eq: gen harm poly})}
            \\
            
            \midrule
            
            Dynamical modes
            & Two decoupled real modes {\scriptsize (\ref{eq: uw modes})}
            & Driving and driven modes {\scriptsize (\ref{eq: par eom qsigma})}
            & One complex mode {\scriptsize (\ref{eq: complex mode})}
            \\  \addlinespace[2pt]
            
            Structure of conserved quantities
            & Sum and difference of two real mode energies {\scriptsize (\ref{eq: sep H})}
            & Total Hamiltonian and energy of the autonomous mode {\scriptsize (\ref{eq: par G})}
            & Real and imaginary parts of a complex energy {\scriptsize (\ref{eq: complex H})}
            \\  \addlinespace[2pt]
            
            Linearized squared frequencies {\scriptsize (\ref{eq: linear PU}), (\ref{eq: linearized qsigma})}
            & Distinct real $\omega_{1,2}^2$
            & Repeated real $\omega_{1,2}^2$
            & Complex conjugate $\omega_{1,2}^2$
            \\
            
            \bottomrule
      \end{tabularx}
      
      \caption{Correspondence between the algebraic properties of the
            recursion operators, the classification of position-dependent
            interactions preserving a constant bi-Hamiltonian structure, and
            the resulting dynamics. For recursion operators restricted to
            $\operatorname{span}\{\mathbbm{1},R_{12},R_{23},R_{13}\}$,
            the three regimes are distinguished by the sign of
            $\Omega=c_2=-\det\widetilde R_g^{(xy)}$.
            The characteristic coordinates are given by
            $u_{1,2}=y+\lambda_{1,2}x$, with the appropriate limiting
            forms for $b_1=0$.
            The dynamical properties refer to the canonical formulation
            $H_{\mathrm{init}}=H_1$, and the linearized frequency
            classification assumes the regular quadratic approximation
            (\ref{eq: quadratic approx}) with $C\neq0$.
            The equation numbers refer to the corresponding results in
            the text.}
      \label{tab:classification}
      
\end{table}


\section{\texorpdfstring{Concluding Remarks}{Conclusion}}
\label{s7}

We have presented a systematic construction of bi-Hamiltonian interacting higher time-derivative systems as deformations of the superintegrable locus of the degenerate Pais--Uhlenbeck model in its two-dimensional representation.
At equal frequencies, the flow admits four compatible constant Poisson structures, whose Hamiltonians span the dynamical symmetry algebra $\mathfrak{u}(1,1)$ of the superintegrable flow. 
The corresponding recursion operators close into the complexification of $\mathfrak{so}(2,1)$ and their associated recursion sequences fall into hyperbolic, parabolic and elliptic regimes.

The position-dependent interactions obtained as deformations of this recursion network are characterized by a single linear partial differential equation with constant coefficients, fixed by the spatial sector of the recursion operator, and comprise all position-dependent interactions that preserve a constant bi-Hamiltonian structure.
For genuine interactions, any constant second Poisson structure lies in the span of those of the free system.
The hyperbolic, parabolic and elliptic regimes of the recursion are inherited by the interactions, which include wave-type, Jordan-type and harmonic polynomials, as well as non-polynomial interactions, and recover the curl-force system of \cite{felski2026curl} as one elliptic case.
The functional independence of the two Hamiltonians is inherited from the momentum dependence of the undeformed system, establishing Liouville integrability independently of the explicit form of the interaction. 

Although these interactions were constructed within the two-dimensional representation, the resulting systems are not confined to it. 
They correspond to genuine single-variable fourth-order equations, whose bi-Hamiltonian structure carries over explicitly to the phase space in $(q, \dot{q}, \ddot{q}, \dddot{q})$. 
Their Hamiltonians and Poisson tensors are constructed in general form, for any interaction of this class and any choice of recursion operator, through a single coordinate transformation.
Contrasting the free equal-frequency system, whose two-dimensional representation does not reproduce the degenerate Pais--Uhlenbeck dynamics, the interacting systems thus define integrable higher time-derivative theories. 
The local invertibility condition for the higher time-derivative formulation also ensures the non-degeneracy of the
corresponding higher time-derivative Lagrangian, whose Ostrogradsky Hamiltonian coincides with the canonical Hamiltonian of the deformed system.
At the linearized level, the hyperbolic, parabolic and elliptic interactions yield Pais--Uhlenbeck equations with distinct real, degenerate and complex conjugate frequencies, and the secular solutions of the degenerate Pais--Uhlenbeck equation are generated by the simplest nilpotent deformation.

Since each interacting system admits explicit bi-Hamiltonian formulations with compatible Poisson structures, they offer additional freedom in the choice of a quantization scheme, which has proven useful in the construction of ghost-free representations of the free Pais--Uhlenbeck model~\cite{felski2026lie, felski2026three, fring2025ghost}. 
The bi-Hamiltonian higher time-derivative models presented here thus provide a natural setting in which such approaches may be extended to interacting systems.


\section*{Acknowledgments}
AlF is supported by JSPS Postdoctoral Fellowships for Research in Japan facilitated through the Alexander von Humboldt foundation, and by JSPS KAKENHI Grant Number JP26KF0009.


\bibliographystyle{pu}
\bibliography{references}

\end{document}